\ifdefined\pdfminorversion
\fi

\documentclass[sigconf,screen]{acmart}

\usepackage{tabularx}
\usepackage{enumitem}
\usepackage{listings}

\copyrightyear{2027}
\acmYear{2027}
\setcopyright{cc}
\setcctype{by}
\acmConference[CHI '27]{Proceedings of the 2027 CHI Conference on Human Factors in Computing Systems}{May 10--14, 2027}{Pittsburgh, PA, USA}
\acmBooktitle{Proceedings of the 2027 CHI Conference on Human Factors in Computing Systems (CHI '27), May 10--14, 2027, Pittsburgh, PA, USA}
\acmDOI{10.1145/3856830.3875880}
\acmISBN{979-8-4007-3071-9/2027/05}

\begin{document}

\title[InterReason]{InterReason: Sharing and Shaping Situated Reasoning\texorpdfstring{\\}{ }with AR Agents}

\author{Chenfei Zhu}
\authornote{Three authors contributed equally to this research.}
\orcid{0009-0003-3408-2876}
\affiliation{%
  \department{School of Mechanical Engineering}
  \institution{Purdue University}
  \city{West Lafayette}
  \state{Indiana}
  \country{USA}
}
\email{zhu1237@purdue.edu}

\author{Bingyi Liu}
\authornotemark[1]
\orcid{0009-0002-6188-0710}
\affiliation{%
  \department{Department of Computer Science}
  \institution{Purdue University}
  \city{West Lafayette}
  \state{Indiana}
  \country{USA}
}
\email{liu3932@purdue.edu}

\author{Xiyun Hu}
\authornotemark[1]
\orcid{0000-0001-9497-6925}
\affiliation{%
  \department{School of Mechanical Engineering}
  \institution{Purdue University}
  \city{West Lafayette}
  \state{Indiana}
  \country{USA}
}
\email{hu690@purdue.edu}

\author{Yuzhao Chen}
\orcid{0009-0005-6196-1176}
\affiliation{%
  \department{Elmore Family School of Electrical and Computer Engineering}
  \institution{Purdue University}
  \city{West Lafayette}
  \state{Indiana}
  \country{USA}
}
\email{chen4863@purdue.edu}

\author{Xinyi Wang}
\orcid{0009-0001-7271-3195}
\affiliation{%
  \department{Edwardson School of Industrial Engineering}
  \institution{Purdue University}
  \city{West Lafayette}
  \state{Indiana}
  \country{USA}
}
\email{wang6185@purdue.edu}

\author{Karthik Ramani}
\orcid{0000-0001-8639-5135}
\affiliation{%
  \department{School of Mechanical Engineering and School of Electrical and Computer Engineering}
  \institution{Purdue University}
  \city{West Lafayette}
  \state{Indiana}
  \country{USA}
}
\email{ramani@purdue.edu}

\renewcommand{\shortauthors}{Zhu, Liu, Hu, et al.}

\begin{abstract}
Wearable AI agents increasingly support reasoning-intensive physical tasks, in which task reasoning is tightly coupled with inspecting and interpreting an evolving environment.
Yet interaction with these agents remains largely centered on their outputs or communicated cues, offering limited opportunities for users to inspect or steer task reasoning as it develops.
We introduce InterReason, an interactive reasoning framework that organizes task reasoning into a shared, structured representation and supports interaction with it by establishing a shared reasoning ground, enabling multimodal and physical participation, and coordinating initiative.
We instantiate the framework in an AR prototype and evaluate it in a mixed-methods study with 16 participants. Our findings suggest that InterReason supported users in understanding and steering agent behavior, while participation in reasoning took different forms across task contexts and varied in perceived value as users' needs evolved. Based on these findings, we derive design implications for future wearable agents.

\end{abstract}



\begin{teaserfigure}
  \centering
  \includegraphics[width=0.84\textwidth]{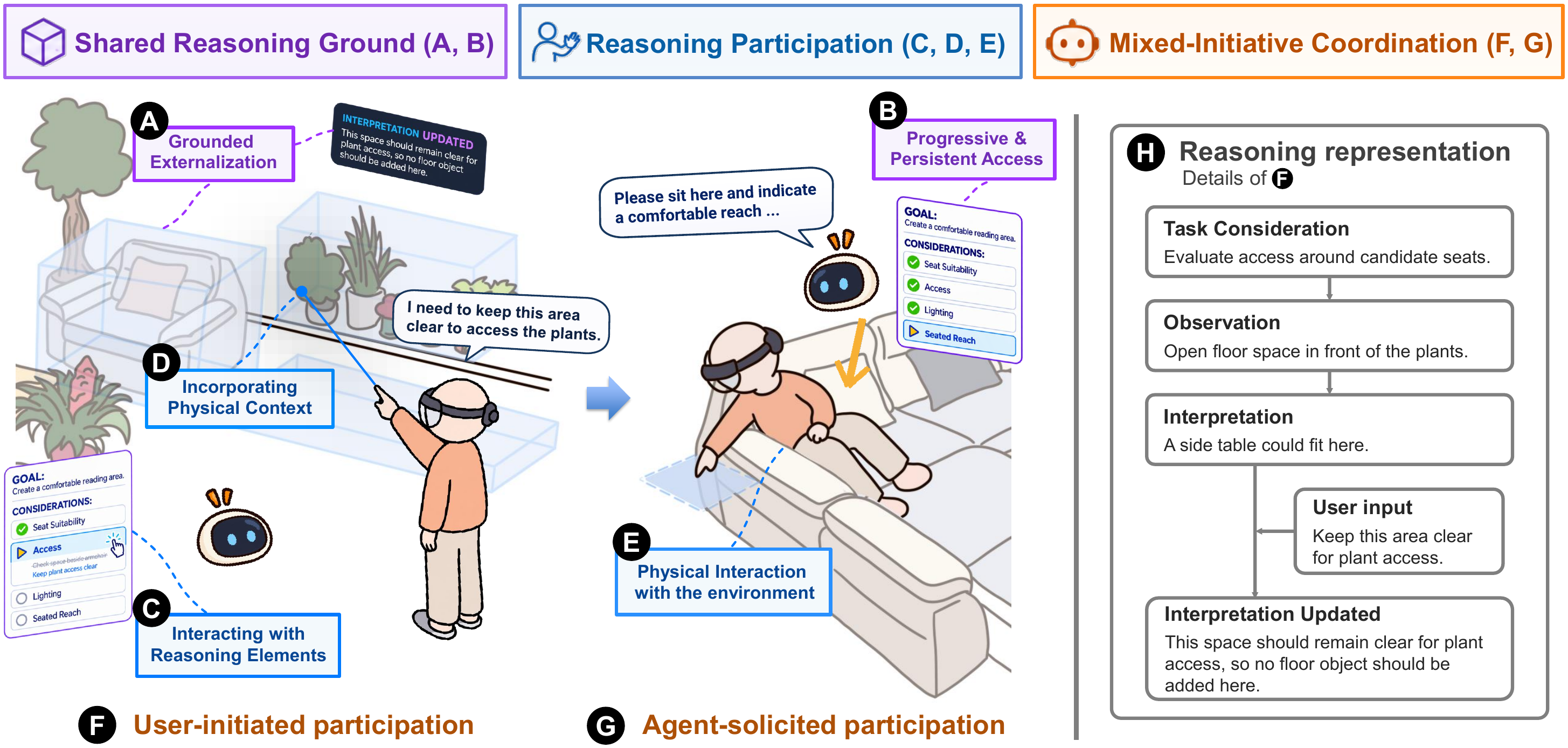}
  \caption{InterReason is an interactive reasoning framework for physical tasks.
    It organizes task reasoning into a shared representation of \emph{Task Considerations}, \emph{Observations}, and \emph{Interpretations} and supports interaction with this representation through three principles.
    \textbf{Establishing a Shared Reasoning Ground.} InterReason presents reasoning alongside relevant objects or regions (A) and keeps current and earlier reasoning accessible (B).
    \textbf{Supporting Reasoning Participation.} Users can revise reasoning elements (C), refer to physical objects or regions through speech and gesture (D), and uncover new evidence through physical action (E).
    \textbf{Coordinating Initiative in Reasoning.} Users can intervene on their own initiative (F), and the agent can request their input or action when needed (G).
    In the reading-area example, the user asks to keep the plants accessible, prompting the agent to rule out a side-table location (F).
    The agent later asks the user to demonstrate a comfortable seated reach to guide side-table placement (G).
    The inset (H) shows how the plant-access request shapes task reasoning through the shared representation.}
  \label{fig:teaser}
  \Description{Overview of InterReason in a living room. An AR task board lists seat suitability, access, lighting, and seated reach for creating a reading area. A user points toward plants and explains that the area must remain clear for access; the displayed interpretation is updated accordingly. In another interaction, the agent asks the user to sit and demonstrate a comfortable reach area. Labels identify seven framework features: A, grounded externalization; B, progressive and persistent access; C, interaction with reasoning elements; D, incorporation of physical context; E, physical interaction with the environment; F, user-initiated participation; and G, agent-solicited participation. These features support a shared reasoning ground, reasoning participation, and mixed-initiative coordination. Inset H traces how a Task Consideration and observation of open floor space lead to an Interpretation, which the user's request to preserve plant access changes.}
  \label{fig:coreasoning_framework}
\end{teaserfigure}

\maketitle

\section{Introduction}

\label{sec:intro}

Wearable AI agents on Augmented Reality (AR) headsets and smart glasses are increasingly being explored to assist people in everyday activities, shaping their decisions and actions in the physical environment~\cite{janaka2024towards,suzuki2025everyday,li2025satori,lee2025sensible}.
Given the real-world consequences of such assistance, enabling users to understand and coordinate with these agents has received sustained research attention, with AR providing a natural medium by situating human--agent interaction within the physical context~\cite{lee2023design,xu2023xair}.
Prior work has explored explaining agent behavior for user evaluation~\cite{xu2023xair,yu2024explainable} and communicating attention and intent to establish mutual understanding~\cite{walker2018communicating,zhang2025prompting,teng2026seeing}.
These approaches support users in understanding agent behavior and intent, facilitating more informed and coordinated human--agent collaboration~\cite{chan2025improving}.

Recent advances in vision--language models (VLMs)~\cite{liu2023visual} and embodied AI~\cite{fung2025embodied} are expanding wearable agents toward reasoning-intensive tasks (e.g., machine diagnosis~\cite{teng2026seeing} and spatial design~\cite{behravan2025generative,xing2024smore}), in which task reasoning is tightly coupled with inspecting and interpreting an evolving physical environment.
For example, machine diagnosis requires inspecting and interpreting machine conditions to identify likely failure causes and determine appropriate repair steps, while further inspection may reveal new evidence that changes the diagnosis.
In such tasks, the resulting assistance is shaped through the evolving reasoning process.
Yet existing work on human--agent interaction focuses primarily on agent outputs or communicated cues~\cite{xu2023xair,teng2026seeing}.
Users can evaluate the assistance provided or adjust their own actions based on these cues, but have limited opportunities to inspect or steer reasoning as it develops.
As a result, misalignments in task understanding or interpretation of the physical situation may remain unresolved, shaping downstream decisions in unintended ways~\cite{shuai2025deepvis,huang2025proactive}.
This raises a new interaction challenge for human--agent collaboration in physical tasks.

Prior work on interactive and mixed-initiative reasoning has explored direct interaction with agent reasoning or planning to support more effective human--agent collaboration.
Interactive Reasoning~\cite{pang2026interactive}, for example, structures chain-of-thought (CoT) reasoning into an editable hierarchy, allowing users to inspect and revise individual reasoning elements to steer agent behavior.
Cocoa~\cite{feng2026cocoa} organizes human--agent collaboration around a shared interactive plan, allowing users and agents to revise steps and coordinate their execution as results become available.
These studies suggest that making intermediate reasoning available for interaction can support users in understanding and steering agent behavior, while mixed-initiative participation supports coordination between users and agents as tasks progress.
These insights provide a promising methodological foundation for rethinking human--agent collaboration in \emph{physical tasks}.

In this work, we explore developing reasoning as an interaction medium for human--agent collaboration in physical tasks, and introduce InterReason, an interactive reasoning framework.
Informed by the characteristics of physical tasks, InterReason organizes physical task reasoning into a shared, structured representation that links \emph{Task Considerations} to \emph{Observations} and \emph{Interpretations} of the physical situation.
InterReason organizes interaction around this representation through three principles: \emph{Establishing a Shared Reasoning Ground} makes reasoning and its physical context accessible; \emph{Supporting Reasoning Participation} enables users to steer reasoning through multimodal and physical interaction; and \emph{Coordinating Initiative in Reasoning} allows either party to initiate participation as reasoning needs evolve.
We instantiate the framework in an AR prototype comprising \emph{Scene Understanding}, a \emph{Reasoning Engine}, and a \emph{Shared Reasoning Interface}, presenting task reasoning in its physical context and allowing users to inspect and participate in developing reasoning in physical tasks.

We conducted a mixed-methods user study with 16 participants.
In a controlled study across two physical tasks, we compared InterReason against an output-oriented baseline to examine users' overall interaction experience and characterized how users participated in reasoning with InterReason.
We further investigated its potential uses and limitations through an open-ended exploratory session in which participants used InterReason for self-chosen physical tasks.
Our findings suggest that InterReason supported users in understanding and steering agent behavior, while participation in reasoning took different forms across task contexts and varied in perceived value as users' needs evolved.
Based on these findings, we derive design implications for future wearable agents.

We highlight the following contributions:

\begin{itemize}
    \item \textbf{InterReason}, an interactive reasoning framework that organizes physical task reasoning into a shared representation linking task considerations to physical evidence and defines principles for user interaction.
    \item A \textbf{prototype AR system} that instantiates the framework, presenting task reasoning in its physical context and enabling users to inspect and steer the process through multimodal interaction.
    \item \textbf{Empirical findings from a mixed-methods study} with 16 participants on users' interaction experience, participation patterns, and the potential uses and limitations of InterReason, informing design implications for future wearable agents.
\end{itemize}

\section{Related Work}
\label{sec:related}

\subsection{Wearable AI Agents for Physical Tasks}

AI agents on AR headsets and smart glasses combine visual perception and multimodal interaction to provide assistance during users' physical activities~\cite{janaka2024towards,davari2024towards,cho2025persistent,lee2024gazepointar}.
Applications include everyday assistance~\cite{huang2025vinci,choi2025designing,li2025satori,lee2025sensible,liu2026visionclaw}, machine tasks~\cite{zhao2025guided,deng2026ai}, cooking~\cite{lee2024cookar}, social assistance~\cite{yang2025socialmind}, learning~\cite{cai2025aiget}, safety warnings~\cite{pei2025attentionar}, and content creation~\cite{cai2024pandalens,su2024sonifyar,lee2025imaginatear,zhu2025agentar}.
By providing assistance directly within the task environment, such assistants can reduce interaction overhead~\cite{lee2024gazepointar,liu2026visionclaw}.

Recent systems increasingly support reasoning-intensive tasks in which task reasoning is tightly coupled with inspecting and interpreting an evolving physical environment~\cite{teng2026seeing,zhao2025guided,behravan2025generative,sun2026jarvis}.
Eye2Eye \cite{teng2026seeing}, for example, uses first-person visual information to support diagnostic reasoning and guide users in identifying faulty circuit components.
Behravan et al.~\cite{behravan2025generative} similarly use a VLM to interpret the functional and visual context of the physical environment to inform the generation of 3D objects.
JARVIS~\cite{sun2026jarvis} observes the outcomes of user actions to assess task progress and adapt subsequent guidance, including additional substeps when difficulties arise.
As such reasoning increasingly shapes agent behavior, it raises questions about how users interact with these agents during physical tasks.

\subsection{Interaction with Wearable AI Agents}
Research on situation awareness and agent transparency provides foundations for communicating agent states, reasoning, and anticipated actions to support human--agent collaboration~\cite{endsley1995toward,chen2018situation}.
Prior work has explored how explanations and communicated attention and intent can support users in interacting with wearable assistants.

\textbf{Explaining Agent Behaviors.}
One line of work uses explanations to help users understand agent behaviors and examines their implications for reliance, team performance, and user agency~\cite{lee2004trust,bansal2021does,wang2025explainable}.
Situated visualization and analytics provide ways to present information alongside the physical objects it concerns~\cite{elsayed2015situated,thomas2018situated,lee2023design}, supporting explanations within the user's task environment.
XAIR~\cite{xu2023xair}, for example, proposes a framework for deciding when, what, and how to explain AI outputs in AR;
Yu et al.~\cite{yu2024explainable} provide textual and graphical counterfactual explanations showing how changes in gaze behavior would alter model predictions, helping users make more effective selections in MR;
and eXplainMR~\cite{wang2025explainmr} supports simulated ultrasound training through textual and visual explanations of recommended probe movements, including differences between current and target ultrasound views.
By explaining agent behavior and its underlying rationale, these approaches support users' understanding and evaluation of agent assistance, providing a basis for appropriate reliance~\cite{lee2004trust,wang2025explainable}.

\textbf{Communicating Attention and Intent.}
Another line of work supports human--agent coordination by communicating attention and intent through multimodal interaction, drawing on grounding in communication~\cite{clark1991grounding} and joint attention~\cite{moll201115,andrist2017looking,huang2011effects}.
GazePointAR~\cite{lee2024gazepointar}, for example, combines eye gaze, pointing gestures, and conversation history to identify the physical objects users refer to in spoken queries;
Zhang et al.~\cite{zhang2025prompting} use head turns and object highlighting to communicate an agent's understanding of spatial and action references while users formulate instructions.
Eye2Eye \cite{teng2026seeing} extends attention coordination with revisable memory and situated feedback to maintain shared understanding during physical activities.
Related human--robot interfaces use AR and gaze cues to communicate robot intent~\cite{walker2018communicating,chan2025improving} and visual feedback to show how robots interpret spoken instructions~\cite{perlmutter2016situated}.
These approaches make agent attention, intent, and understanding more explicit, enabling users to identify misunderstandings and coordinate with the agent.

Existing work supports human--agent collaboration by enabling users to understand and coordinate with agents during physical tasks.
Eye2Eye \cite{teng2026seeing}, in particular, focuses on aligning users' and agents' understanding of intentions and task context.
Following this line of work, we further investigate how developing reasoning can serve as an interaction medium to support human--agent collaboration in physical tasks.
We draw on prior work on interactive and mixed-initiative reasoning to inform the design of this interaction.
\subsection{Interactive and Mixed-Initiative Reasoning}

Prior work on interactive and mixed-initiative reasoning explores how users can participate in agent reasoning and planning to steer agent behavior, and how this participation can be coordinated as tasks progress.
Interactive reasoning research organizes intermediate reasoning for user inspection~\cite{li2025reasongraph,zhu2026landscape} and revision~\cite{cai2023human,pang2026interactive,shuai2025deepvis,wang2026designerlyloop}.
Interactive Reasoning~\cite{pang2026interactive}, for example, presents reasoning as an editable topic hierarchy, allowing users to revise considerations and clarify assumptions before the model generates a final response.
DeepVIS~\cite{shuai2025deepvis} similarly exposes stepwise reasoning during visualization generation, allowing users to identify intermediate errors and make targeted corrections.
Recent XR research has also begun exploring interaction with intermediate representations~\cite{zhang2024vrcopilot,hou2025echoladder}.
EchoLadder~\cite{hou2025echoladder}, for instance, presents intermediate design suggestions that users can inspect, selectively apply, undo, or regenerate during VR scene creation, with its evaluation showing benefits for creativity and perceived control over the developing scene.
These studies suggest that direct interaction with intermediate reasoning and planning can support users in understanding and steering agent behavior in reasoning-intensive tasks.

Mixed-initiative interaction further addresses how user control and agent activity can be coordinated as tasks progress~\cite{horvitz1999principles,jiang2015mixed,li2026mixed,mozannar2025magentic}, with shared understanding of tasks and roles providing a basis for coordination~\cite{cannon1993shared,he2023interaction}.
Cocoa~\cite{feng2026cocoa}, for example, provides a shared plan that allows users and agents to edit steps, assign their execution, and revise the plan as results become available.
Its evaluation showed improved agent steerability compared with a chat interface, without a significant difference in ease of use.
Other work further explores how agent-initiated requests can support users in communicating their needs and influencing task planning and execution~\cite{chen2023asking,ramrakhya2025grounding,shen2025elba,zhang2025clarify}.
Ask-before-Plan~\cite{zhang2024ask}, for example, asks clarifying questions that allow users to specify missing task requirements before the agent constructs a plan, and Huang et al.~\cite{huang2025proactive} examine how targeted questions enable users to express knowledge and requirements that were not included in their initial requests.
By coordinating participation as tasks progress, these approaches support users in steering agent activity while drawing on its capabilities to pursue their goals.

Prior work on interactive and mixed-initiative reasoning has shown that interacting with intermediate reasoning and shared plans can help users understand and steer agents, as well as coordinate their work.
However, this work has focused primarily on producing and revising digital artifacts, such as visualizations and research documents, and offers limited support for collaboration in physical tasks, in which task reasoning is grounded in and develops through observation and action in the physical environment, drawing on the complementary information and capabilities of users and agents.
To address this gap, we introduce InterReason, an interactive reasoning framework for physical tasks.
InterReason organizes developing task reasoning into a shared representation grounded in physical evidence and defines principles for interacting with it.
We instantiate this framework in an AR prototype.
It presents task reasoning in AR by displaying reasoning elements alongside their physical referents, allowing users to examine the agent's assessments in context and steer the process through spatial interaction, supporting human--agent collaboration in physical tasks.

\section{Interactive Reasoning for Physical Tasks}
\label{sec:situated_coreasoning_framework}

We present InterReason, an interactive reasoning framework for physical tasks.
Figure~\ref{fig:coreasoning_framework} provides an overview of the framework.
Building on insights from interactive and mixed-initiative reasoning~\cite{pang2026interactive,feng2026cocoa}, we consider how developing reasoning in physical tasks can serve as an interaction medium through which users can understand and steer agent behavior.
In physical tasks, reasoning is shaped by situated context, evolving task states, and distributed information and capabilities, which in turn influence how interaction around task reasoning should be organized.
We first characterize these properties and then discuss how they inform InterReason.

\subsection{Characteristics of Physical-Task Reasoning}
\label{sec:physical_reasoning_characteristics}

Drawing on prior work, we identify three characteristics of reasoning in physical tasks that may shape interaction around it:

\textbf{C1: Task reasoning is grounded in situated evidence.}
Reasoning about a physical task depends on observations of the physical situation and interpretations of what those observations imply for the task~\cite{ma2022sqa3d,linghu2026scenecot,song2025deepthink3d}.
The implications of the same physical condition may differ depending on the task goals, requirements, or user preferences being considered~\cite{suchman2007human,teng2026seeing,newman2024degustabot}.
For example, in spatial design, the same narrow clearance between two pieces of furniture may be acceptable when maximizing usable space, but problematic when maintaining an accessible passage is a priority.
Human participation in such reasoning may therefore involve not only the task considerations themselves, but also how they are grounded in and interpreted against situated evidence.

\textbf{C2: Task reasoning develops through observation and action.}
Reasoning in physical tasks develops as the task unfolds.
Current reasoning may motivate further observation or physical action, while the resulting evidence or changes to the physical situation may alter subsequent reasoning~\cite{suchman2007human,kirsh1994distinguishing,sun2026jarvis}.
For example, a suspected machine fault may prompt further inspection or testing of a component, while the revealed evidence may validate the initial diagnosis or imply a different cause and repair step.
Opportunities for human participation may therefore arise throughout the task as new observations and action outcomes reshape subsequent reasoning.

\textbf{C3: Task reasoning depends on distributed information and capabilities.}
Information and capabilities required for task reasoning may be distributed between the user and agent~\cite{hutchins1995cockpit,singh2022ask4help}.
Agents may need to elicit users' unstated requirements or contextual knowledge before determining how to proceed~\cite{zhang2024ask,ramrakhya2025grounding,huang2025proactive,teng2026seeing}.
For example, machine diagnosis may rely on the user's knowledge of the machine's recent behavior and ability to inspect or manipulate its components, together with the agent's knowledge of possible faults and repair procedures.
The role of each party in the reasoning process may therefore vary as different information or action needs arise.

\begin{table*}[t]
    \centering
    \caption{Core elements of the structured reasoning process.}
    \label{tab:reasoning_elements}
    \Description{Four reasoning elements are defined with an example. Goal is the overall objective, such as arranging a room for a small-group discussion. A Task Consideration is a task-level issue, such as maintaining an accessible passage. An Observation is a physical condition used as evidence, such as a table close to a wall. An Interpretation states its implication for the consideration, such as the placement potentially obstructing the passage.}
    \begin{tabular*}{\linewidth}{@{\extracolsep{\fill}}lll@{}}
    \toprule
    \textbf{Element} & \textbf{Role} & \textbf{Example} \\
    \midrule

    \emph{Goal} &
    The overall task objective. &
    Arrange the room for a small-group discussion. \\

    \emph{Task Consideration} &
    A task-level issue to examine in pursuing the goal. &
    Maintain an accessible passage. \\

    \emph{Observation} &
    A relevant physical condition considered as evidence. &
    A table positioned close to the wall. \\

    \emph{Interpretation} &
    What an observation implies for the current consideration. &
    The placement may obstruct the passage. \\

    \bottomrule
    \end{tabular*}
\end{table*}

\subsection{InterReason Framework}
\label{sec:coreasoning_framework}

The InterReason framework draws on these characteristics and insights from interactive and mixed-initiative reasoning to organize human--agent interaction around physical task reasoning.

\subsubsection{Structuring Reasoning for Interaction}

To support interaction with physical-task reasoning, InterReason defines a structured representation informed by prior work on situated reasoning~\cite{linghu2026scenecot} and interactive reasoning~\cite{wang2026designerlyloop,cai2023human}.
This representation supports a grounded, stepwise task reasoning process by linking task considerations with physical evidence through discrete, addressable elements that users can inspect and revise.

Given a task goal, reasoning is organized around a set of \emph{Task Considerations}, each representing a task-level issue to examine.
A consideration develops through \emph{Observations} of physical conditions and \emph{Interpretations} of what those observations imply for the task.
Some Task Considerations may require several supporting checks, each of which can motivate further \emph{Observation--Interpretation} updates.
The resulting \emph{Observations} and \emph{Interpretations} collectively inform the assessment of the consideration.
Reasoning then proceeds to the next consideration, with assessments across considerations informing the final output.
This progression is not strictly linear: later considerations may prompt the agent to revisit earlier ones, while new considerations may also emerge as reasoning unfolds.
Table~\ref{tab:reasoning_elements} summarizes these core reasoning elements and their roles.

This representation serves as a shared task state for user interaction, with the LLM's internal reasoning outside its scope.
During a task, the agent generates structured outputs that add or revise Task Considerations, Observations, and Interpretations within the representation.
Users can interact with these elements, with relevant updates incorporated into subsequent reasoning to steer task progression.
Implementation details are provided in Section~\ref{sec:reasoning_engine}.

We use the following terms throughout the paper.
\begin{itemize}
    \item \textbf{Task reasoning.} The agent's process of interpreting information about the physical environment and inferring how to accomplish a task.
    \item \textbf{Reasoning representation.} The explicit structure InterReason uses to represent task reasoning as a shared task state that users can interact with to shape how the reasoning develops.
    \item \textbf{Reasoning elements.} The addressable components of the reasoning representation, including Task Considerations, Observations, and Interpretations.
\end{itemize}

\subsubsection{Interaction Principles}

The InterReason framework organizes interaction around this representation through three principles: establishing a shared reasoning ground, supporting reasoning participation, and coordinating initiative in reasoning.
These principles build on interactive and mixed-initiative reasoning while accounting for the characteristics of physical-task reasoning identified in Section~\ref{sec:physical_reasoning_characteristics}.

\textbf{Establishing a Shared Reasoning Ground.}
Interactive reasoning requires intermediate reasoning to be available as a reference for interaction.
In physical tasks, this shared ground must also preserve the connection between reasoning and situated evidence (C1) and remain coherent and accessible as reasoning develops through observation and action (C2), building on established accounts of grounding and shared task understanding~\cite{clark1991grounding,cannon1993shared}.

\begin{itemize}
    \item \textbf{Grounded Externalization (Figure~\ref{fig:teaser}A).}
    Developing reasoning is externalized~\cite{pang2026interactive,shuai2025deepvis} while preserving its connection to the physical context.
    Reasoning elements are presented together with the situated evidence and physical referents on which they depend~\cite{elsayed2015situated,thomas2018situated,lee2023design}: Observations remain associated with the relevant objects or regions, while Interpretations retain their links to the Observations and Task Considerations they inform.
    This allows users to inspect reasoning together with the situated evidence that grounds it.

    \item \emergencystretch=1em \textbf{Progressive and Persistent Access (Figure~\ref{fig:teaser}B).}
    The shared ground foregrounds the current reasoning focus and its situated context while retaining previously established reasoning for later reference.
    As new Observations, Interpretations, and revisions emerge, users can inspect the current reasoning while retaining access to earlier reasoning~\cite{pang2026interactive,wang2026designerlyloop,feng2026cocoa}.
\end{itemize}

\textbf{Supporting Reasoning Participation.}
Reasoning participation refers to users' interaction with reasoning elements or the physical environment to influence the agent's developing reasoning. These forms of participation reflect how physical-task reasoning depends on situated interpretation (C1), develops through observation and action (C2), and may draw on information or capabilities held by the user (C3).

\begin{itemize}
    \item \textbf{Interacting with Reasoning Elements (Figure~\ref{fig:teaser}C).}
    Users can introduce, revise, reprioritize, or revisit Task Considerations, correct Observations, or reshape Interpretations~\cite{pang2026interactive,wang2026designerlyloop}.
    Such input may affect one or several related elements without requiring users to manually manipulate the underlying reasoning structure.

    \item \textbf{Incorporating Physical Context (Figure~\ref{fig:teaser}D).}
    Users can use multimodal input, including language, gesture, and spatial reference~\cite{lee2024gazepointar,zhang2025prompting,teng2026seeing,wanna2023multimodal,perlmutter2016situated}, to associate physical entities or regions with existing reasoning or bring additional ones into consideration.

    \item \textbf{Physical Interaction with the Environment (Figure~\ref{fig:teaser}E).}
    Physical interaction with the environment, such as further inspection or manipulation of physical objects, can reveal new situated evidence or alter the physical conditions on which ongoing reasoning depends~\cite{kirsh1994distinguishing}. These outcomes can then inform corresponding reasoning updates.
\end{itemize}

Across these forms, the framework is designed to support consequential and legible participation~\cite{pang2026interactive,wang2026designerlyloop}.
User interactions with reasoning elements or the physical environment are interpreted using the current reasoning and physical context, with the resulting updates incorporated into the affected reasoning elements, made visible in the shared ground, and carried into subsequent reasoning.

\begin{figure*}[t]
    \centering
    \includegraphics[width=\textwidth]{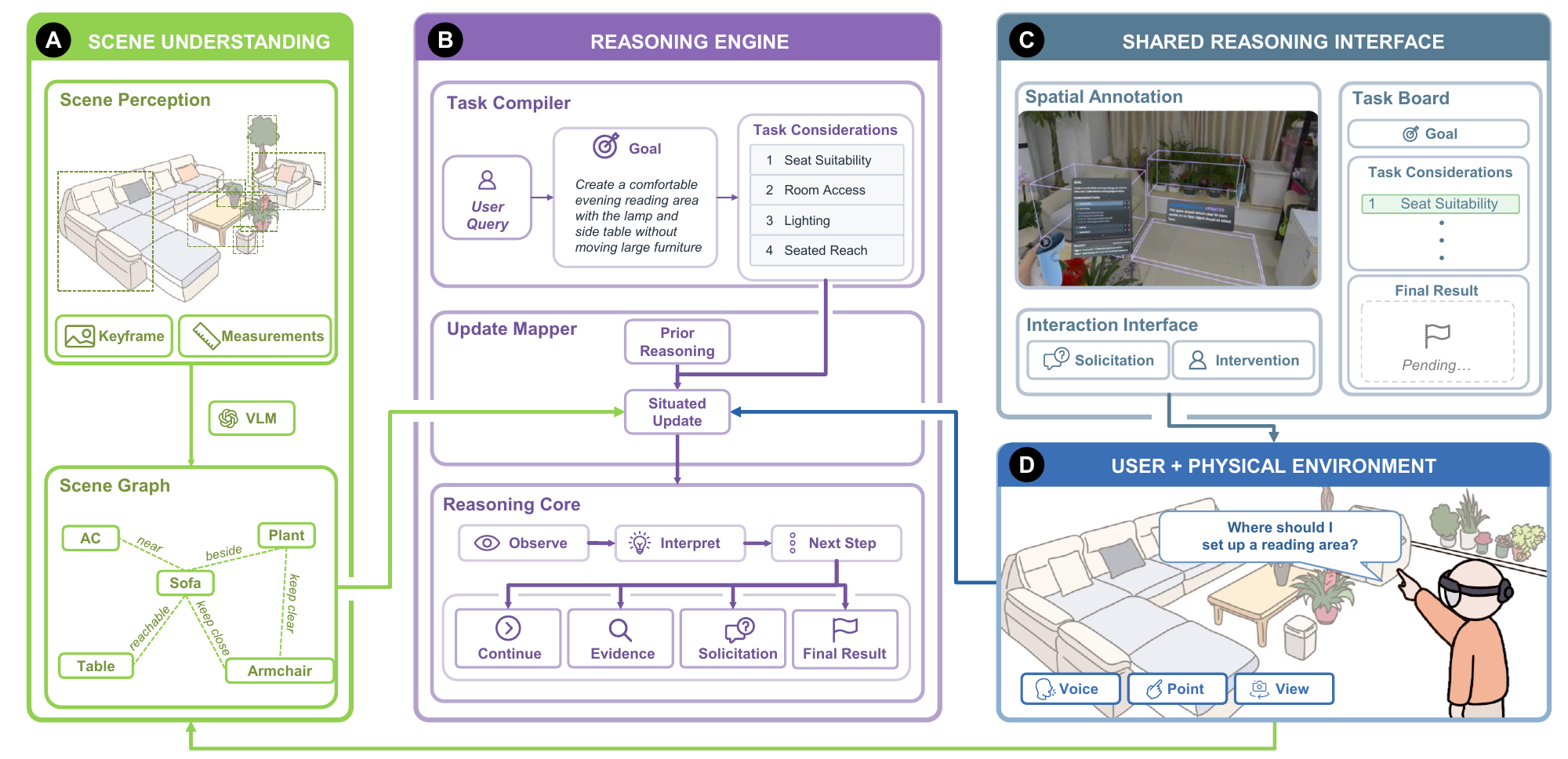}
    \caption{Overview of InterReason. (A) Scene Understanding maintains task-relevant physical evidence and entities. (B) The Reasoning Engine structures the task and incorporates Situated Updates into developing reasoning. (C) The Shared Reasoning Interface presents grounded reasoning and supports Interventions and Solicitations. (D) User interaction and changes in the physical environment provide new situated information for subsequent reasoning.}
    \label{fig:system_overview}
    \Description{System architecture with four connected areas. A, Scene Understanding, combines camera keyframes and spatial measurements into a scene graph of physical entities. B, the Reasoning Engine, converts a user query into a goal and task considerations, associates situated updates with prior reasoning, and develops observations and interpretations. It can continue reasoning, seek evidence, request user participation, or produce a final result. C, the Shared Reasoning Interface, presents a task board and spatial annotations and supports interventions and solicitations. D, the user and physical environment, supplies voice, pointing, and views of the scene. Arrows show information flowing between perception, reasoning, the interface, and subsequent user interaction.}
\end{figure*}

\textbf{Coordinating Initiative in Reasoning.}
Mixed-initiative interaction allows either party to initiate participation~\cite{horvitz1999principles,jiang2015mixed}.
New participation needs may emerge as reasoning develops (C2), while the information or capabilities needed to address them may be distributed between the user and agent (C3).

\begin{itemize}
    \item \textbf{User-Initiated Participation (Figure~\ref{fig:teaser}F).}
    Users can intervene as reasoning develops whenever they recognize a need to participate, without waiting for a predefined participation point. Such needs may arise when the reasoning omits a relevant Task Consideration or Observation, or includes a questionable Interpretation~\cite{pang2026interactive,wang2026designerlyloop}.

    \item \textbf{Agent-Solicited Participation (Figure~\ref{fig:teaser}G).}
    When ongoing reasoning depends on information or capabilities unavailable to the agent in the current context, such as contextual knowledge, user judgment, or physical interaction with the environment, the agent can solicit human participation~\cite{pang2026interactive,zhang2024ask,ramrakhya2025grounding,singh2022ask4help,chen2023asking}.
    Such requests remain tied to the consideration or reasoning need that motivates them.
\end{itemize}

Together, these principles make developing reasoning an interaction medium: it becomes accessible through the shared ground; users can shape it through its reasoning elements and physical context; either party can initiate participation as reasoning develops; and the resulting revisions become part of the shared ground for subsequent interaction.

\section{InterReason Prototype}
\label{sec:system}

InterReason implements the framework described in
Section~\ref{sec:coreasoning_framework} through three subsystems
(Figure~\ref{fig:system_overview}).
\emph{Scene Understanding} maintains situated evidence and spatial references;
the \emph{Reasoning Engine} structures and revises task reasoning; and the
\emph{Shared Reasoning Interface} makes that reasoning available for inspection
and participation.
The system uses the reasoning elements defined in
Table~\ref{tab:reasoning_elements} to connect user input and physical evidence
to the developing task.

\subsection{System Walkthrough}
\label{sec:system_interaction_overview}
\begin{figure*}[tp]
    \centering
    \includegraphics[width=\textwidth]{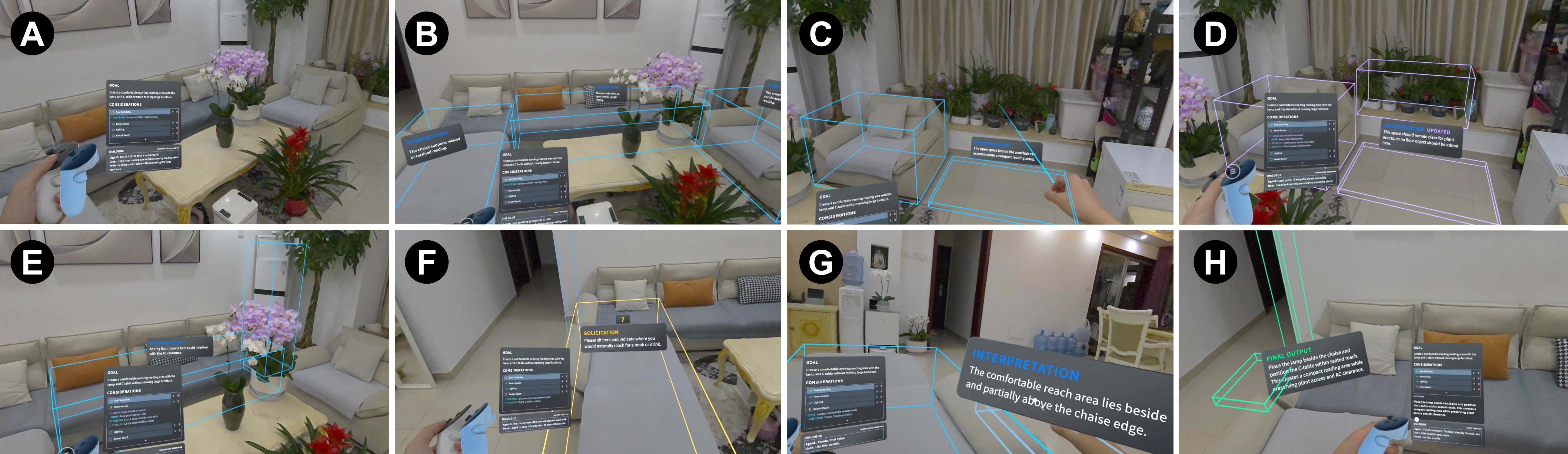}
    \caption{Walkthrough of InterReason for arranging a reading area.
\textbf{(A)} goal specification;
\textbf{(B)} identification of three candidate seats;
\textbf{(C--D)} user clarification of plant access and corresponding reasoning revision;
\textbf{(E)} discovery of an air-conditioner clearance conflict;
\textbf{(F--G)} agent-requested demonstration of seated reach; and
\textbf{(H)} final lamp and side-table placement.}
    \label{fig:walkthrough}
    \Description{Eight first-person AR views illustrate arranging a floor lamp and side table as a reading area without moving large furniture. A: the user specifies the goal. B: the system examines three candidate seats. C: the user points out that access to the plants must remain clear. D: the system revises its interpretation of the nearby space. E: a closer view reveals an air-conditioner clearance conflict at another candidate. F: the agent requests a seated-reach demonstration. G: the demonstration identifies a comfortable region for the side table beside the chaise. H: the final arrangement places the lamp beside the chaise and the table within reach. Spatial boxes and text panels connect reasoning to relevant objects and regions.}
\end{figure*}

Figure~\ref{fig:walkthrough} illustrates a layout design task.
The user asks InterReason to arrange a floor lamp and side table as a reading
area without moving the room's large furniture
(Figure~\ref{fig:walkthrough}A).
The system organizes its reasoning around Task Considerations concerning seat
suitability, access, lighting, and seated reach, and presents Observations and
Interpretations beside three candidate seats
(Figure~\ref{fig:walkthrough}B).
The user points toward the plants and explains that the adjacent area must
remain clear (Figure~\ref{fig:walkthrough}C).
The system revises its earlier Interpretation of the space beside the
armchair, excluding furniture placement there
(Figure~\ref{fig:walkthrough}D).
A closer view reveals an air conditioner beside the second candidate,
ruling out that location because the placement would interfere with
air-conditioner clearance (Figure~\ref{fig:walkthrough}E).
For the remaining chaise, the system asks the user to demonstrate a comfortable
seated reach (Figure~\ref{fig:walkthrough}F).
The demonstration informs its assessment of the region suitable for the side
table (Figure~\ref{fig:walkthrough}G).
The final output recommends placing the lamp beside the chaise and the side
table within the demonstrated reach area, while preserving plant access and
air-conditioner clearance (Figure~\ref{fig:walkthrough}H).

\subsection{Scene Understanding}
\label{sec:scene_understanding}

Scene Understanding maintains the situated evidence and physical references
used in task reasoning through \emph{Scene Perception} and the
\emph{Scene Graph} (Figure~\ref{fig:system_overview}A).

\textbf{Scene Perception.}
The \emph{Scene Perception} component provides visual and spatial evidence
from the user's environment.
Visual evidence is organized around a \emph{Keyframe}, a selected egocentric
camera frame associated with a task request, user input, or a system-requested
view.
Each Keyframe is synchronized with headset pose and available pointing and
hand-pose information, preserving the physical context in which the
information was provided.
Scene Perception also supports spatial measurements such as distance,
direction, and clearance.
Further inspection or manipulation can reveal new evidence or change the
physical conditions relevant to reasoning.
Continuous sensing maintains the localization of previously established
physical entities, but tracking and viewpoint changes alone do not advance
the reasoning.

\textbf{Scene Graph.}
The \emph{Scene Graph} is a persistent representation of task-relevant
\emph{Entities}: physical objects or regions referenced during the task.
It maintains their identities, spatial properties, evidence sources, and
relevant spatial relations.
Scene Graph Entities link Keyframe evidence to available 3D geometry registered to the room (Table~\ref{tab:scene_graph_fields}).
Spatial queries use this geometry to compute measurements such as distance and clearance and to determine relative positions.
The Scene Graph can store spatial conclusions as semantic facts linked to supporting evidence.
Entities enter the Scene Graph when they become relevant to the task rather
than whenever they are detected.
Their stable identities allow later evidence, user references, and spatial
presentations to remain associated with the same objects or regions across
changing viewpoints.

\begin{table*}[tp]
    \centering
    \small
    \caption{Structure of Scene Graph entities.}
    \label{tab:scene_graph_fields}
    \Description{Scene Graph fields are grouped by purpose. Identity fields record a unique ID, label, and description. 3D geometry records the world-coordinate center, half-dimensions and orientation of the 3D bounding box, and a spatial anchor pose. Image localization records a Keyframe-pixel bounding box and normalized mask points. Evidence sources include the Keyframe ID, detection source, and links to evidence. Semantic facts store statements or relations and links to supporting evidence.}
    \begin{tabularx}{\linewidth}{@{}p{0.16\linewidth}p{0.31\linewidth}p{0.10\linewidth}X@{}}
        \toprule
        \textbf{Purpose} & \textbf{Field} & \textbf{Data type} & \textbf{Meaning} \\
        \midrule
        Entity identity & \texttt{entityId}, \texttt{label}, \texttt{description} & string & Unique ID, name, and description. \\
        \addlinespace
        3D geometry & \texttt{bounds.center} & number[3] & Position \((x,y,z)\) in world coordinates. \\
        & \texttt{bounds.halfExtents} & number[3] & Half-dimensions of the 3D bounding box. \\
        & \texttt{bounds.rotation} & number[4] & Orientation of the 3D bounding box. \\
        & \texttt{anchorTransform} & pose & Pose of the spatial anchor associated with the entity. \\
        \addlinespace
        Image localization & \texttt{observation.bbox} & number[4] & Bounding box \((x_1, y_1, x_2, y_2)\) in Keyframe pixels. \\
        & \texttt{observation.maskHullUv} & object[] & Normalized mask points \((x,y)\). \\
        \addlinespace
        Evidence sources & \texttt{observation.frameId}, \texttt{observation.source} & string & Keyframe ID and detection source. \\
        & \texttt{evidenceRefs} & number[] & IDs linking to source evidence. \\
        \addlinespace
        Semantic facts & \texttt{semanticFacts[].statement} & string & Fact or relation associated with the entity. \\
        & \texttt{semanticFacts[].evidenceRefs} & number[] & IDs linking to evidence for that fact. \\
        \bottomrule
    \end{tabularx}
\end{table*}

\subsection{Reasoning Engine}
\label{sec:reasoning_engine}

\begin{figure*}[tbp]
    \centering
    \includegraphics[width=\textwidth]{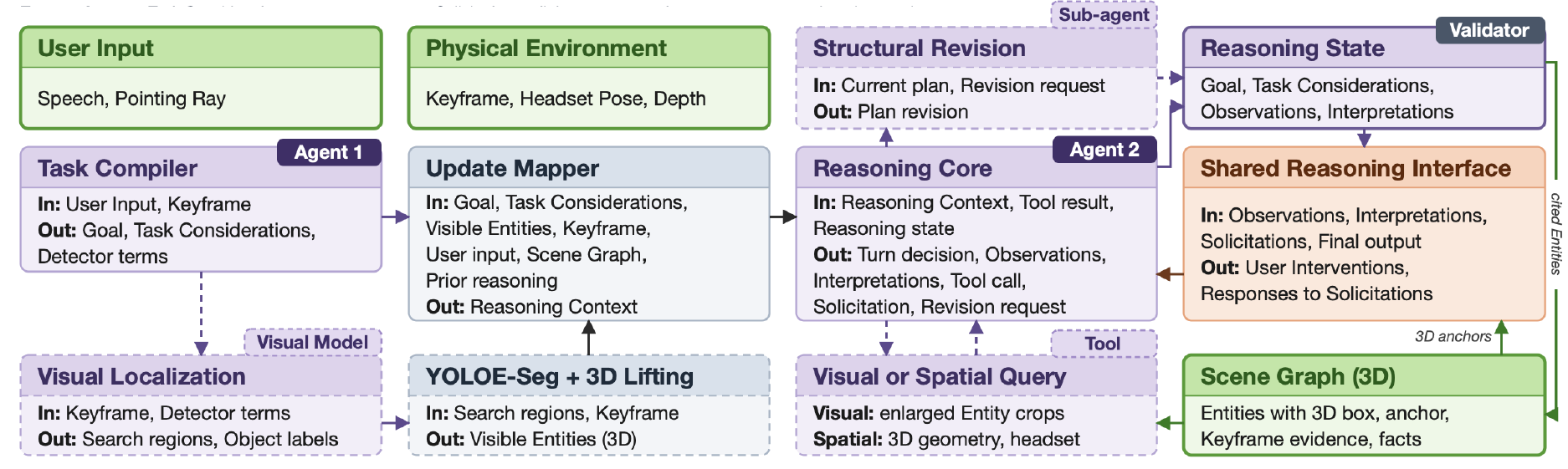}
    \caption{\textbf{Implementation of the Reasoning Engine.}
    The Task Compiler (Agent 1), Reasoning Core (Agent 2), and Structural Revision sub-agent use separate prompts with the same vision-language model.
    The Update Mapper uses deterministic code to assemble context for the active Task Consideration.
    The Task Compiler's detector terms guide Visual Localization, which supplies search regions to YOLOE-Seg.
    The headset localizes detected instances in 3D.
    Validated outputs update the Reasoning State, and Entities cited in that state enter the Scene Graph.
    The Shared Reasoning Interface uses their 3D anchors for Spatial Annotations and location-specific Solicitations.}
    \label{fig:implementation_details}
    \Description{A data-flow diagram of the Reasoning Engine. The Task Compiler turns user input into a goal, task considerations, and detector terms. Visual Localization and YOLOE-Seg identify visible objects, which the headset localizes in 3D. The Update Mapper combines visible entities, Keyframe evidence, user input, and prior reasoning for the Reasoning Core. The Core can produce observations and interpretations or request a visual query, spatial query, plan revision, or user participation. Validated outputs update the Reasoning State. Cited entities enter the 3D Scene Graph, whose geometry informs spatial queries and whose anchors support interface annotations. Interventions and responses feed back into reasoning.}
\end{figure*}

The Reasoning Engine connects situated evidence and user participation to the
structured reasoning process through the \emph{Task Compiler},
\emph{Update Mapper}, and \emph{Reasoning Core}
(Figure~\ref{fig:system_overview}B).
Figure~\ref{fig:implementation_details} shows the implementation of the Reasoning Engine.

\textbf{Task Compiler.}
The \emph{Task Compiler} converts the user's request into the Goal and an
initial set of Task Considerations.
It also identifies the types of Entities and information that may be relevant
to examining those considerations.
These elements are generated from the user's request.

\textbf{Update Mapper.}
A \emph{Situated Update} is newly available, task-relevant information from
the physical scene or user interaction that may affect developing reasoning.
The \emph{Update Mapper} associates each Situated Update with candidate
Entities, relevant Task Considerations, prior reasoning, and any pending
agent request.
For user input, it brings together the utterance, available pointing and
hand pose, the synchronized Keyframe, and the reasoning available at the
time of interaction.
Existing Entity references and evidence dependencies identify reasoning
elements that may be affected, including elements outside the current
reasoning focus.
These associations provide context for the Reasoning Core; they do not
determine the meaning of the input or the revisions to make.

\textbf{Reasoning Core.}
The \emph{Reasoning Core} develops the active Task Consideration through
Observations and Interpretations.
Each Observation retains its evidence source, while each Interpretation is
associated with the Observations and Task Consideration it informs.
A consideration may develop through several Observation--Interpretation
updates before it can be assessed.
The Reasoning Core uses these elements to interpret new information
and determine how it affects the task.
An update may extend the current reasoning, revise one or more related
elements, reopen an earlier Task Consideration, or introduce a new one.
Unaffected reasoning is preserved, and revised elements remain linked to
the reasoning they replace.
When further evidence is needed, the Reasoning Core identifies an
additional visual or spatial query.
When progress instead depends on information or capabilities unavailable
to the agent in the current context, it issues a \emph{Solicitation}:
an explicit request for user participation tied to the unresolved
consideration or reasoning need.
The system waits for the user's response before resuming reasoning.
New evidence and responses return as Situated Updates.
Once the relevant Task Considerations have been sufficiently addressed,
their assessments and supporting evidence inform the final output.

\subsection{Shared Reasoning Interface}
\label{sec:shared_reasoning_interface}

The Shared Reasoning Interface provides access to the shared reasoning ground
and supports participation through the \emph{Task Board},
\emph{Spatial Annotation}, and \emph{Interaction Interface} components
(Figure~\ref{fig:system_overview}C).

\begin{figure}[tbp]
    \centering
    \includegraphics[width=\linewidth]{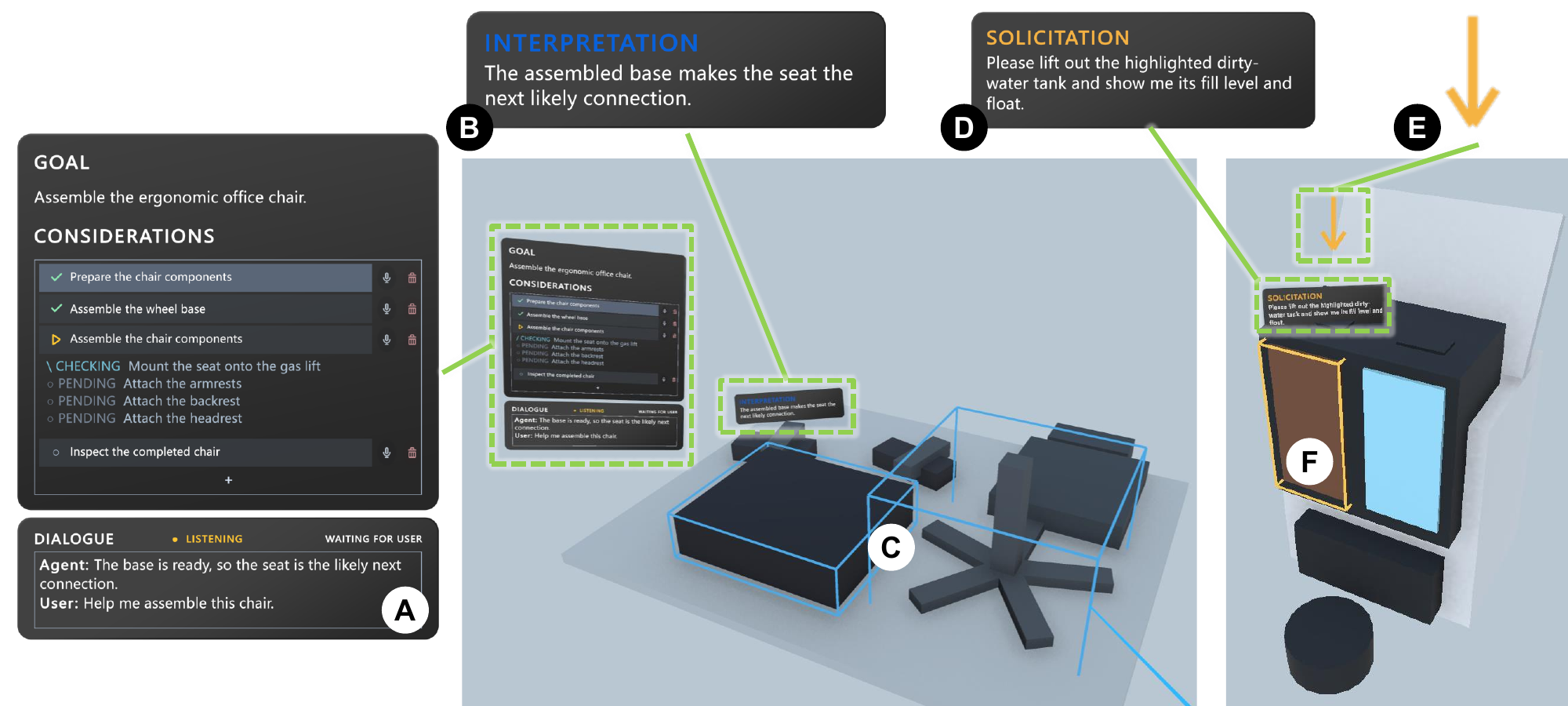}
    \caption{The Shared Reasoning Interface. (A) The Task Board provides persistent access to the Goal, Task Considerations, reasoning progress, and dialogue. (B, C) The Spatial Annotation presents Observations and Interpretations at their physical referents. (D, E, F) Solicitations are presented with spatial cues that indicate where user observation or action is needed.}

    \label{fig:system_interface}
    \Description{Shared Reasoning Interface illustrated with chair assembly and a cleaning-device water tank. A shows a task board containing the goal, task considerations, completed and pending checks, and dialogue. B enlarges an interpretation that the assembled chair base makes the seat the likely next connection. C marks the physical components with spatial bounding boxes. D enlarges an agent request to lift the dirty-water tank and show its fill level and float. E marks a downward directional arrow, and F marks the highlighted tank. The examples show how persistent task information, interpretations, and requests are presented with physical references.}
\end{figure}

\textbf{Task Board.}
The \emph{Task Board} presents the Goal, Task Considerations, their current
status, and the final output (Figure~\ref{fig:system_interface}A).
It foregrounds the active Task Consideration while retaining completed and
revised reasoning for later inspection, providing a persistent reference
as the reasoning focus changes.

\textbf{Spatial Annotation.}
The \emph{Spatial Annotation} presents Observations and Interpretations beside
the physical Entities they concern (Figure~\ref{fig:system_interface}B--F).
Observations and Interpretations (Figure~\ref{fig:system_interface}B) are positioned near their physical referents
(Figure~\ref{fig:system_interface}C), preserving the connection between
reasoning and situated evidence.
Solicitations (Figure~\ref{fig:system_interface}D) can likewise be spatially anchored to the relevant object or
region (Figure~\ref{fig:system_interface}F) and accompanied by directional or highlighting cues that indicate
where user observation or action is needed
(Figure~\ref{fig:system_interface}E).
These annotations retain their associations with the Observations,
Interpretations, Task Considerations, or Solicitations they represent.

\textbf{Interaction Interface.}
An \emph{Intervention} is user input intended to modify or redirect the developing reasoning.
The \emph{Interaction Interface} component accepts Interventions as reasoning develops,
rather than only at predefined task stages.
Users can introduce, revise, reprioritize, or revisit Task Considerations;
correct Observations; or reshape Interpretations.
Speech, pointing, and hand pose allow users to refer to existing reasoning
and physical Entities or bring additional Entities into consideration.
Inspection and manipulation can also provide evidence or reveal changes
to the physical conditions under discussion.
Table~\ref{tab:interaction_signals} summarizes the information associated
with this input.
The resulting changes are presented through the Task Board and Spatial Annotation, making their effects on the affected reasoning elements available
for inspection.
The component also presents Solicitations together with the consideration
or reasoning need that motivates them.
These requests draw on the user's information and capabilities:
\begin{itemize}
    \item \textbf{Situated knowledge:} information about the local situation
    that the system cannot reliably obtain itself;
    \item \textbf{User judgment:} preferences, evaluations, or task-specific
    tradeoffs that require the user's judgment;
    \item \textbf{Embodied action:} physical observation or manipulation needed
    to reveal additional evidence.
\end{itemize}
Spatial markers or directional cues can indicate where observation or
action is needed.
Responses are captured through the same input channels and associated
with the Solicitation they address.

\begin{table*}[t]
    \centering
    \caption{Information associated with an Intervention or response to a Solicitation.}
    \label{tab:interaction_signals}
    \Description{Four input and context sources support reasoning interaction. Speech supplies timestamped utterances expressing information, corrections, preferences, or revisions. Pointing and hand pose supply candidate physical or interface references but do not independently resolve user intent. Physical context supplies a synchronized camera keyframe and headset pose as evidence of the situation. Reasoning context supplies the active task consideration, displayed observations and interpretations, and any pending solicitation, connecting input to the reasoning available when the user interacted.}
    \small
    \setlength{\tabcolsep}{3.5pt}
    \begin{tabularx}{\linewidth}{@{}l>{\raggedright\arraybackslash}p{0.332\linewidth}>{\raggedright\arraybackslash}X@{}}
        \toprule
        \textbf{Input or context} &
        \textbf{Associated information} &
        \textbf{Role in reasoning interaction} \\
        \midrule

        Speech &
        Timestamped utterance &
        Expresses task information, corrections, preferences, or intended revisions. \\
        \addlinespace[2pt]

        Pointing and hand pose &
        Pointing ray and tracked hand pose &
        Provides candidate physical or interface referents without independently resolving the user's intended reference. \\
        \addlinespace[2pt]

        Physical context &
        Synchronized Keyframe and headset pose &
        Provides evidence of the physical situation associated with the interaction. \\
        \addlinespace[2pt]

        Reasoning context &
        Active Task Consideration, displayed Observations and
        Interpretations, and pending Solicitation &
        Connects input to the reasoning available when the user intervened or responded. \\

        \bottomrule
    \end{tabularx}
\end{table*}

\subsection{Implementation}
\label{sec:implementation}

The AR client is implemented in Unity~6~\cite{unity6} for Meta Quest~3S
passthrough AR~\cite{meta_passthrough}.
It captures egocentric camera frames, speech, hand and controller poses, pointing
rays, headset pose, Environment Depth, and available scene geometry.
A Python FastAPI backend maintains session state, the Scene Graph, and reasoning
state, and communicates with the headset through HTTP and persistent WebSocket
connections.
Scene Perception combines three sources of physical evidence.
We use GPT-5.6 Terra~\cite{openai_gpt56terra} as the visual model for extracting
task-relevant semantic information from selected Keyframes,
YOLOE-Seg~\cite{wang2025yoloe} for open-vocabulary instance localization and
segmentation, and Meta Quest Environment Depth and spatial APIs
~\cite{meta_depth_api,meta_mr_scene} for device-derived 3D geometry and metric
spatial queries.
The Update Mapper uses pointing information and synchronized Keyframes to associate spatial references in user input with candidate Entities and relevant reasoning elements.
The Reasoning Core uses Entity references in spatial queries, and the Shared Reasoning Interface uses the corresponding locations to anchor Spatial Annotations and location-specific Solicitations.
For reasoning, the Task Compiler and Reasoning Core use GPT-5.6 Terra~\cite{openai_gpt56terra}.
The backend validates structured model outputs before applying them to the reasoning state and requests automatic repair when outputs violate the required constraints.
Speech input is transcribed using GPT-4o Transcribe~\cite{openai_gpt4o_transcribe},
and agent speech is synthesized using GPT-4o Mini TTS~\cite{openai_gpt4o_mini_tts}.
Condensed versions of the principal prompts used by the Task Compiler, visual
model, and Reasoning Core are provided in Appendix~\ref{app:reasoning_prompt}.

\section{Illustrative Cases}
\label{sec:applications}

\begin{figure*}[tp]
    \centering
    \includegraphics[width=\textwidth]{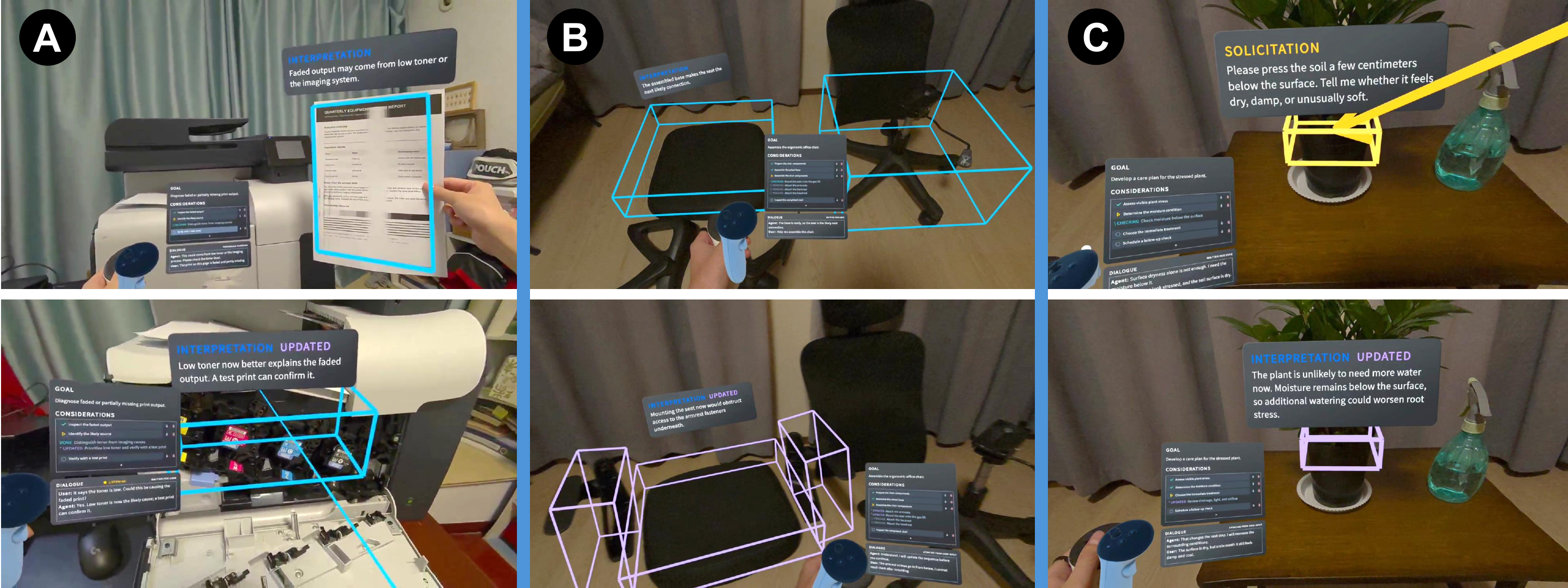}
    \caption{Illustrative cases of InterReason: (A) machine diagnosis, (B) chair assembly, and (C) plant care. Each column shows two stages of reasoning and interaction.}
    \label{fig:application_scenarios}
    \Description{Three columns show two stages of illustrative tasks. A, printer diagnosis: a faded print initially suggests low toner or an imaging-system issue; after the user identifies a low-toner warning, the interpretation favors low toner and proposes a test print. B, chair assembly: the system initially considers mounting the seat on the assembled base; the user raises access to underside armrest fasteners, and the updated interpretation recognizes that mounting the seat first would obstruct that access. C, plant care: the agent requests a check below the soil surface; after the user reports damp soil, the updated interpretation advises against additional watering. Bounding boxes and text panels show the physical references and changing reasoning.}
\end{figure*}

Beyond the spatial design example shown in~\autoref{fig:walkthrough}, we demonstrate the application potential of InterReason through three illustrative cases, as shown in Figure~\ref{fig:application_scenarios}.

\textbf{Printer Diagnosis.}
InterReason allows users to understand how observed symptoms inform the agent's diagnosis and to introduce additional information that may change its judgment.
In Figure~\ref{fig:application_scenarios}A, a user shows a faded printout, which the agent interprets as potentially related to low toner or an imaging-system issue. The user then points out the printer's low-toner warning and asks whether it could explain the symptom. The agent incorporates this information, considers low toner more likely, and suggests a test print to further check the diagnosis.
Rather than simply receiving diagnostic instructions, the user can participate in how possible causes are considered as new evidence becomes available.

\textbf{Chair Assembly.}
InterReason allows users to intervene in how the agent reasons about an assembly sequence before earlier decisions create constraints for later steps.
In Figure~\ref{fig:application_scenarios}B, the agent considers the base ready for the seat to be mounted. The user points out that attaching the seat at this stage could make the armrest fasteners underneath harder to access. The agent revises the sequence so that the underside attachments are completed before the seat is mounted.
The user can therefore influence how the assembly sequence is organized without having to specify a complete alternative plan.

\textbf{Plant Care.}
InterReason allows users to understand what information is still needed before the agent makes a care recommendation and to provide that information through physical inspection.
In Figure~\ref{fig:application_scenarios}C, the agent considers whether a stressed plant needs water but cannot determine the moisture below the soil surface from appearance alone. It asks the user to check the soil a few centimeters below the surface. When the user reports that the soil is still damp, the agent revises its interpretation and concludes that additional watering is unlikely to be appropriate.
Here, physical inspection provides information unavailable from the current view and helps the user understand why the plant's surface appearance alone is insufficient to determine whether watering is needed.

\section{User Study Design}
\label{sec:user_study}

We conducted a mixed-methods user study to investigate how InterReason affects human--agent interaction in physical tasks.
Our study focuses on three research questions:

\begin{itemize}
    \item \textbf{RQ1.} How does InterReason affect users' awareness of task reasoning, their ability to influence it, and their overall interaction experience compared to a baseline system?

    \item \textbf{RQ2.} How does user participation in task reasoning unfold through interaction with InterReason?

    \item \textbf{RQ3.} What potential uses and limitations do users identify for InterReason?
\end{itemize}

\subsection{Participants and Setup}
\label{sec:study_participants}

\begin{figure}[tbp]
    \centering
    \includegraphics[width=\linewidth]{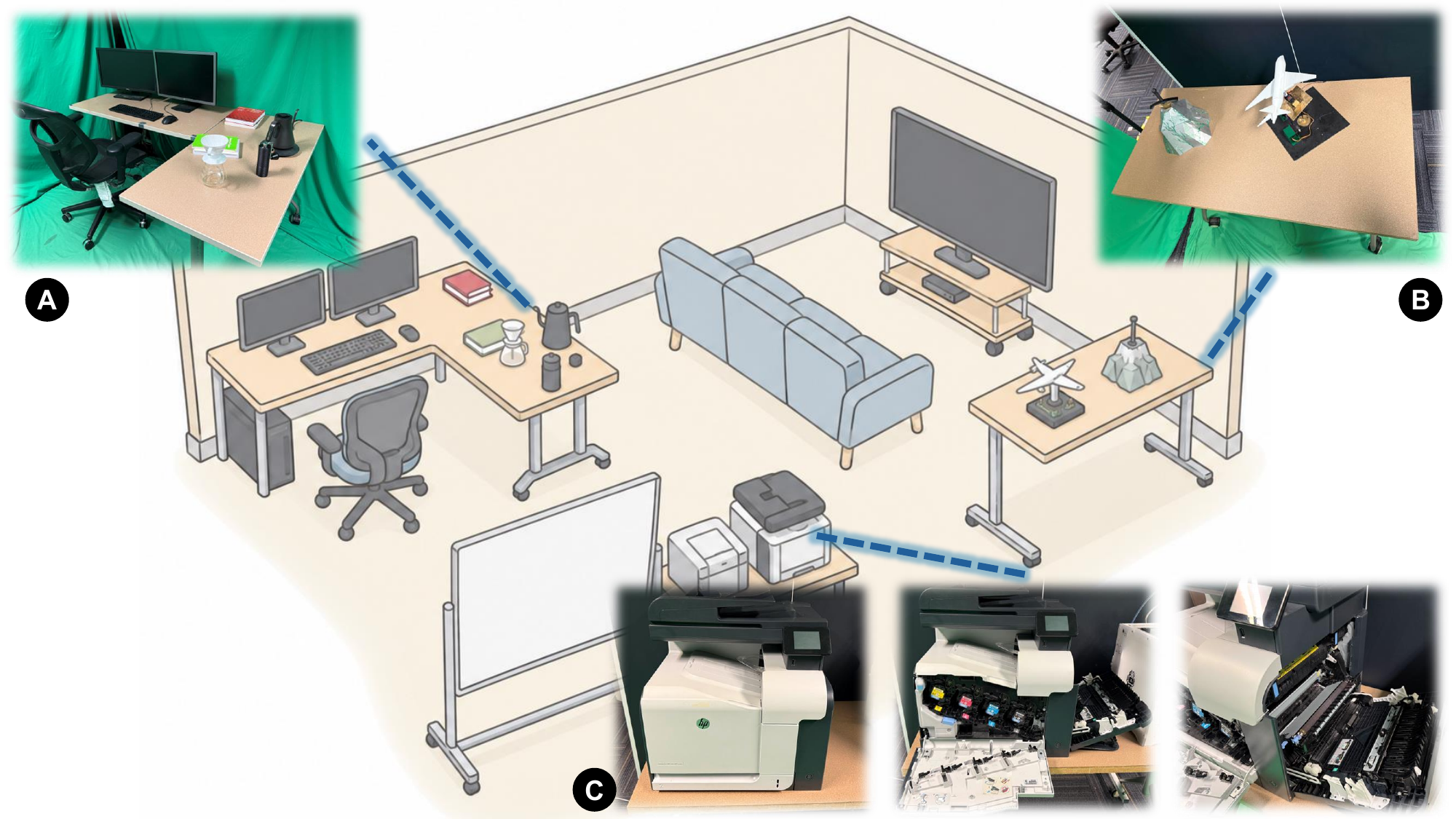}
    \caption{Overview of the laboratory environment used in the study. The space included an office workstation and coffee station, a printing area, a lounge area, and an object-display area, with open space between them for situated interaction. (A--B) Two candidate locations used in the \textit{Layout Design} task, where participants worked with the agent to configure a temporary standing workstation for prototype assembly. Candidate A contained books and coffee-making equipment, whereas Candidate B contained two physical display models. (C) Printer used in the \textit{Machine Diagnosis} task; its front and right-side panels could be opened for inspection during troubleshooting.}
    \label{fig:study_environment}
    \Description{Isometric overview of the study room with photographs of task locations. The room includes a dual-monitor office workstation and coffee area, a sofa and television, a display table, printers, and a whiteboard, with circulation space between them. A shows the candidate work surface with books and coffee-making equipment. B shows the alternative surface with two display models. These are the two candidate locations for the temporary assembly workstation. C shows the study printer in closed and opened configurations, including its front and right-side panels.}
\end{figure}

We recruited 16 participants (14 male and 2 female), aged between 22 and 31 years ($M = 27.31$, $SD = 2.77$). Of the 16
participants, 7 were familiar with AR/VR applications, while the remaining 9 participants had little prior exposure to AR or
VR technologies. All participants had prior experience using generative-AI assistants. The study took place in a research laboratory environment, as shown in Figure~\ref{fig:study_environment}. Before the
study, participants were introduced to the study procedure and environment, signed the consent form, completed a
background questionnaire, and completed a short warm-up activity to familiarize themselves with the InterReason interaction.
The entire study lasted approximately 90 minutes per participant, and each participant received compensation in the
form of a \$20 e-gift card. This user study was conducted under a university-approved IRB protocol.

\subsection{Tasks and Procedure}
\label{sec:study_procedure}

The study comprised a controlled comparison across two physical tasks, followed by an open-ended exploratory session.

\subsubsection{Session 1: Controlled Study.}

In this controlled session, we evaluated users' interaction experience with InterReason compared to a baseline system and examined how participation in reasoning unfolded across task contexts.
We selected two tasks that require reasoning about the physical situation:

\begin{itemize}

    \item \textbf{Layout Design.}
    Participants worked with the agent to create a temporary standing workstation for prototype assembly using a work mat, battery-powered light, and small parts container.
    They considered two candidate locations in the environment (\autoref{fig:study_environment}A--B), communicated their workspace needs, and could inspect, try, and revise proposed arrangements before accepting a practical layout.

    \item \textbf{Machine Diagnosis.}
    Participants worked with the agent to diagnose abnormal vertical lines appearing on printed pages (\autoref{fig:study_environment}C).
    As the diagnosis developed, they could show affected output, inspect accessible printer components, and perform test prints to provide further information.
    Internal cleaning was simulated for safety.
    The task concluded when the available evidence supported either confirmation of normal printer operation or a recommendation for further troubleshooting or professional service.

\end{itemize}

The two tasks were designed to provide distinct reasoning contexts.
Pilot testing confirmed that both tasks provided sufficient opportunities for interaction with the agent and could be completed in comparable amounts of time.
To ensure that the agent had the necessary task knowledge, we provided task-specific information for each task.

\textbf{Baseline System.} We compared InterReason with an \textbf{output-oriented} baseline.
The baseline used the same VLM and perception models, task-specific prompts, and user input modalities as InterReason, but presented only task output with concise rationales through visual and conversational interaction.
It could highlight the physical entities referenced in the output or rationales, but did not maintain the intermediate reasoning as an interaction object during the task.
After receiving the agent's output, users could continue interacting with the agent to advance the task, with the agent updating its output based on new information provided by the user.
The comparison examined output-oriented interaction and interaction with developing reasoning.

We used four counterbalanced assignments that varied task--condition pairing and task order, ensuring that each task was equally represented in both conditions and that each condition occurred equally often first.
The four assignments are provided in Appendix~\ref{app:study_counterbalancing}.
Each participant completed both tasks and experienced both interaction conditions once.
Each task lasted up to 15 minutes.
After each task, participants completed a seven-point Likert-type questionnaire assessing their interaction experience, together with the raw NASA-TLX~\cite{hart1988development}.
The six post-task questionnaire items are provided in Table~\ref{tab:study_questionnaire} in Appendix~\ref{app:study_materials}.

\subsubsection{Session 2: Open-Ended Exploration.}

In the second session, participants used InterReason to explore additional physical tasks in the study environment without a predefined task procedure.
They were asked to select a task in which the agent would need to examine the surrounding environment and consider multiple factors before deciding how to proceed.
Participants could reformulate the task, abandon it, or switch to another task during the session.
The exploration lasted up to 20 minutes.
After the session, participants completed a seven-point Likert-type questionnaire assessing the system's interaction features, together with the System Usability Scale (SUS)~\cite{brooke1996sus}.

During the study, we collected first-person recordings and timestamped interaction logs of user inputs, system responses, and reasoning-state updates.
The study concluded with a semi-struc\-tured interview.
Participants were asked to compare their experiences across the two conditions, reflect on how they understood and influenced the agent during each task, and discuss potential uses of InterReason based on the exploratory session and limitations encountered across both sessions.
The interviewer asked follow-up questions about interactions that participants considered useful, difficult, or unexpected.
Interviews were audio-recorded and transcribed.

\subsection{Data Analysis}

We analyzed the study data using a mixed-methods approach.
For each questionnaire item and raw NASA-TLX dimension, we used Wilcoxon signed-rank tests to compare participants' paired responses between InterReason and the baseline and reported the resulting test statistics and $p$-values.
We used participants' interview accounts to contextualize their ratings and perceived differences between the two conditions.
To examine how participation unfolded with InterReason, we qualitatively analyzed the controlled-task recordings, interaction logs, and interview transcripts to identify recurring interaction patterns and characterize participation across the two tasks.
Two authors coded the recordings and discussed discrepancies to reach agreement on the identified patterns.
Participants were counted once per pattern and could be included in multiple patterns.
To identify potential uses and limitations, we conducted a thematic analysis of session recordings and interview accounts, examining uses explored or proposed by participants and interaction difficulties encountered across both sessions.

\begin{figure*}[t]
    \centering
    \includegraphics[width=0.9\textwidth]{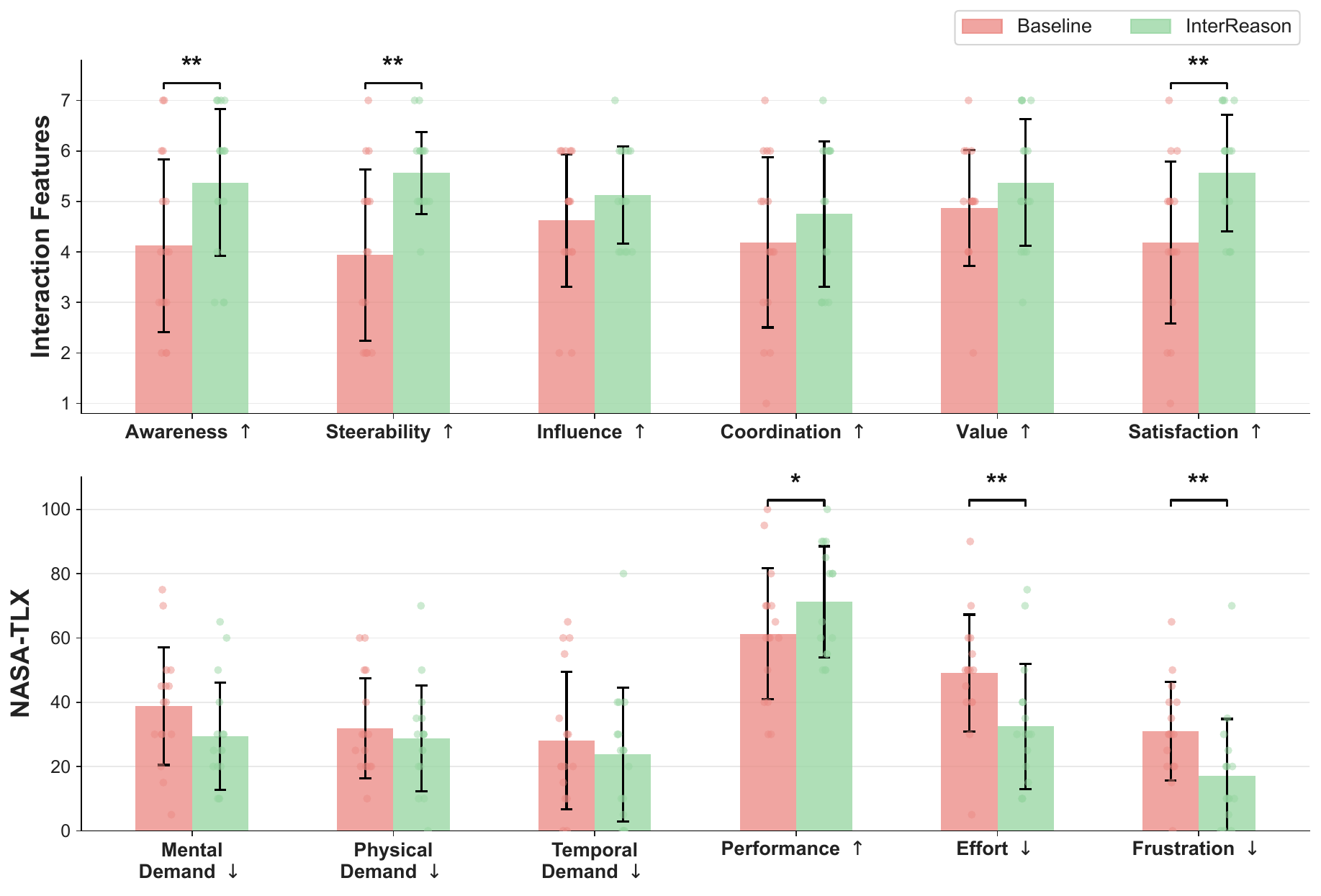}
    \caption{Post-task questionnaire and raw NASA-TLX ratings for InterReason and the output-oriented baseline ($N=16$). The post-task questionnaire measures Awareness, Steerability, Influence, Coordination, Value, and Satisfaction. Raw \mbox{NASA-TLX} ratings cover Mental Demand, Physical Demand, Temporal Demand, Performance, Effort, and Frustration. Points show individual participant ratings, with bars summarizing responses across participants. Following the figure's notation, $**$ denotes $p<.05$ and $*$ denotes $.05\leq p<.10$ in paired Wilcoxon signed-rank tests; the latter does not meet the $.05$ significance threshold.}
    \label{fig:rq1_condition_comparison}
    \Description{Two grouped bar charts compare post-task ratings from 16 participants for the baseline and InterReason. Red bars represent the baseline and green bars represent InterReason; dots show individual ratings and error bars show variability. The upper chart contains six seven-point interaction measures. InterReason has higher mean ratings on all six, with statistically significant differences for Awareness, Steerability, and Satisfaction, but not Influence, Coordination, or Value. The lower chart contains six NASA-TLX dimensions. InterReason has significantly lower Effort and Frustration; other differences are not statistically significant. In this figure, two stars indicate p below .05, while one star indicates p from .05 to below .10, not significance at .05. Full statistics are in Table 7.}
\end{figure*}

\section{Results}
\label{sec:study_results}

\subsection{Awareness, Influence, and Interaction Experience (RQ1)}
\label{sec:results_rq1}

Figure~\ref{fig:rq1_condition_comparison} summarizes participants' post-task questionnaire responses and raw NASA-TLX ratings.
Complete descriptive statistics and paired test results are provided in Table~\ref{tab:rq1_statistics} in the appendix.
Compared with the output-oriented baseline, InterReason received significantly higher ratings for Awareness ($M=5.38$ vs.\ $4.13$, $p=.043$), Steerability ($M=5.56$ vs.\ $3.94$, $p=.010$), and Satisfaction with the final outcome ($M=5.56$ vs.\ $4.19$, $p=.027$).
Influence, Coordination, and Value ratings were also higher on average, but the differences were not statistically significant.
Participants reported significantly lower Effort ($M=32.50$ vs.\ $49.06$, $p=.015$) and Frustration ($M=17.19$ vs.\ $30.94$, $p=.033$) with InterReason on the raw NASA-TLX.
No significant differences were found in Mental Demand, Physical Demand, Temporal Demand, or Performance.
Qualitative analysis of the recordings and interviews revealed two recurring patterns that help explain these results.

\textbf{Understanding and Influencing Task Reasoning.}
 Participants highlighted that access to developing task reasoning helped them understand how the agent approached the task and identify opportunities to intervene:
\textit{``I could see what it was looking at and how it used that information. That helped me understand why it came to that conclusion and where I could step in''} (P3).
Participants used subsequent reasoning updates to see how the agent had interpreted their input:
\textit{``It understood that the coffee area needed to stay usable, not just that I disliked that location. I could see it checking the next option with that in mind''} (P3).
 Participants also valued this access when they saw no need to intervene.
\textit{P13} explained, \textit{``I did not need to change what it was doing, but seeing its reasoning helped me understand what it was considering at each step.''}

\textbf{Selective Engagement.}
Participants did not attend equally to every part of the agent's reasoning.
They were more likely to engage when an unresolved issue called for their judgment, but paid less attention to familiar or already settled considerations.
Reasoning updates also helped participants recognize when a concern no longer needed their attention.
\textit{``Once I saw that it had taken printer access into account, I could let it continue and focus on the next issue without explaining that requirement again''} (P16).
Having to wait through these considerations or respond to further requests was sometimes perceived as unnecessary effort.
\textit{P9} explained, \textit{``I wanted to follow it when we were deciding which surface would work. Once that was clear, I wanted it to move on without checking everything with me.''}
These experiences also contextualize the Value ratings: participants weighed the benefits of reasoning access against the attention and interaction it required.

\subsection{Participation in Developing Reasoning (RQ2)}
\label{sec:results_rq2}
We examined how users participated in task reasoning with InterReason across the two controlled tasks.

\begin{figure*}[tbp]
    \centering
    \includegraphics[width=\textwidth]{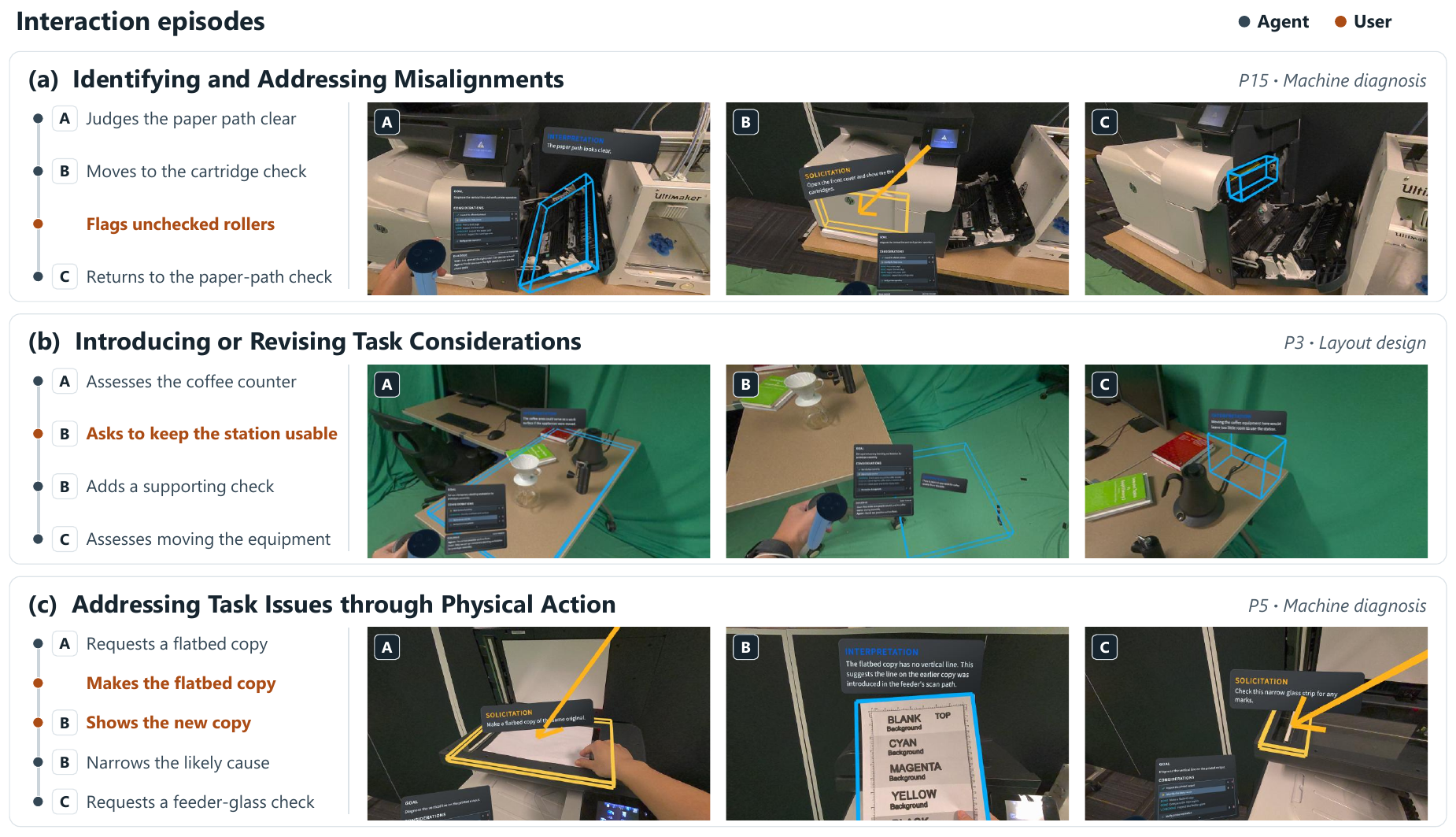}
    \caption{\textbf{Three episodes of participation with InterReason.}
    \textbf{(a)} The agent judged the paper path clear from a partial view and moved on to the cartridge check.
    P15 pointed out that the rollers had yet to be inspected, prompting the agent to reopen the paper-path check.
    \textbf{(b)} As the agent assessed the coffee counter as a possible work surface, P3 asked to keep the coffee station usable during assembly.
    The agent added a supporting check and used it to assess whether the station would remain usable if the equipment was moved.
    \textbf{(c)} At the agent's request, P5 made and showed a flatbed copy.
    The agent compared it with the earlier feeder copy, narrowed the likely cause to the feeder's scan path, and asked P5 to inspect the feeder glass.
    Labels A--C link timeline events to the corresponding screenshots.}
    \label{fig:episode_timelines}
    \Description{Three rows pair event timelines with three AR screenshots each. In machine diagnosis, P15 points out unchecked rollers after the agent moves on from the paper path, and the agent reopens the check. In layout design, P3 asks to keep the coffee station usable, and the agent adds and applies a supporting check. In a second diagnosis example, P5 makes and shows a flatbed copy at the agent's request. The comparison narrows the diagnosis, and the agent requests a check of the feeder glass. Letters A through C match timeline events to screenshots.}
\end{figure*}

\textbf{Forms of Participation.}
We identified several recurring patterns of interaction with InterReason.
Figure~\ref{fig:episode_timelines} helps illustrate these patterns with study episodes.
For each pattern, we report the number of participants who exhibited it.

\begin{itemize}[leftmargin=0pt,itemindent=1.6em,labelsep=0.5em,topsep=4pt,itemsep=4pt,parsep=0pt]
    \item \textbf{Identifying and Addressing Misalignments (\(N = 11\)).}
    Participants identified and corrected the agent's physical referents, interpretations of evidence, or understanding of previously stated task requirements.
    In a machine diagnosis example (Figure~\ref{fig:episode_timelines}a), the agent judged the paper path clear from a partial view and moved on to the next check.
    P15 noticed that the paper-path check was marked complete and pointed out that the rollers had not yet been inspected, prompting the agent to reopen the check for a closer look.

    \item \textbf{Introducing or Revising Task Considerations (\(N = 9\)).}
    Participants changed the scope or sequence of task reasoning by introducing, revising, or reprioritizing Task Considerations or their supporting checks.
    In a layout design example (Figure~\ref{fig:episode_timelines}b), the agent was assessing whether the coffee area could serve as a work surface.
    P3 specified that the coffee station needed to remain usable during assembly.
    They explained, \textit{``Seeing it consider clearing the coffee area made me realize that people would still need to use it during assembly, so I raised that issue.''}
    The agent incorporated this requirement as a supporting check.

    \item \textbf{Addressing Task Issues through Physical Action (\(N = 11\)).}
    Participants addressed issues raised during task reasoning by inspecting physical conditions, testing proposed options, or carrying out relevant task steps.
    In a machine diagnosis example (Figure~\ref{fig:episode_timelines}c), P5 made and showed a flatbed copy at the agent's request, helping narrow the diagnosis to the feeder's scan path.
    Seeing the developing task reasoning could also prompt participants to initiate their own actions (\(N = 6\)).
    P7 explained, \textit{``When I saw it considering a mark on the glass, I wanted to take a closer look.
    I noticed a spot and showed it to the agent to see whether that could explain the line.''}
    These physical actions revealed new evidence that informed the agent's subsequent reasoning.

    \item \textbf{Revisiting Earlier Reasoning (\(N = 5\)).}
    Participants returned to earlier reasoning to review the basis for an assessment, compare previously evaluated options, or inform a later task decision.
    During layout design, P10 revisited the completed room access consideration while deciding where to stand at the display table.
    They explained, \textit{``I went back to see what it had said about the aisle space. There seemed to be enough room, so I decided to work from that side of the table.''}
\end{itemize}

 Users' forms of participation also varied across the two tasks.
In layout design, participants drew on contextual knowledge and personal preferences to refine how the agent evaluated candidate locations.
In machine diagnosis, participation often centered on physical checks that informed subsequent assessments, with some participants relying more on the agent to direct the diagnosis.
\textit{P5} explained, \textit{``I relied on it to decide which checks were relevant. I mainly checked what it asked me to and reported what I found, rather than suggesting another diagnostic direction.''}
One participant also felt that the structured troubleshooting process limited opportunities to pursue other questions.
These patterns suggest that participation varied with the reasoning issues under consideration, the knowledge and physical capabilities users could draw on, and the opportunities available to extend the reasoning.

\textbf{Developing Participation through Mixed Initiative.}
Participation sometimes developed beyond the issue that initially prompted it.
An agent request could lead users to raise an additional concern, while a user question could prompt the agent to seek further evidence.
For example, during layout design, the agent asked \textit{P9} to stand at a candidate work surface and assess whether the position was comfortable for assembly.
The participant noticed that someone passing behind them could interfere with their movements and raised this concern, prompting the agent to reconsider circulation during use.
\textit{P9} explained, \textit{``It asked whether I could work comfortably there. When I stood there, I also realized that someone walking behind me could get in the way, so I wanted it to consider that.''}
User-initiated interactions could similarly prompt further checks.
\textit{P12} questioned why the agent still considered the printer mechanism a possible cause after a direct print appeared normal.
The agent suggested comparing it with a copied page, prompting the participant to run another check and notice that the line appeared only on the copy.
This result redirected the diagnosis toward the scanning path.
These interactions suggest that the initial question or request did not determine the scope of subsequent participation: users could introduce additional concerns, while agents could request further inspection to develop the reasoning.

\subsection{Potential Uses and Limitations (RQ3)}
\label{sec:results_rq3}

\subsubsection{Potential Uses}
Participants explored multiple tasks during the open-ended session, including object manipulation, spatial design, search and retrieval, inspection, and procedural guidance, and discussed additional uses during interviews.
Several participants envisioned InterReason as useful for learning unfamiliar tasks in physical settings, such as assembly, equipment use, or other activities where understanding depends on the surrounding objects and conditions.
Rather than receiving only a final answer or sequence of instructions, they wanted to understand the agent's reasoning while attempting the task themselves.
\textit{P8} suggested, \textit{``For something I have never done before, I would want to understand how it was approaching the problem while I tried it myself.''}
These suggestions point to a potential role for reasoning interaction in situated learning, where users develop an understanding of a task while engaging with the physical context in which it takes place.
Participants also saw value in tasks that develop through continued observation and adjustment. In activities such as inspection, object manipulation, or procedural guidance, what to do next may depend on what users notice or change in the environment.
\textit{P10} noted, \textit{``For these kinds of tasks, I don't think you can just give me all the steps at the beginning. I might notice something while I'm doing it, and then we need to figure out what to do next.''}
Access to the agent's reasoning could help users understand why a particular condition or action matters and how new observations affect subsequent decisions, rather than treating the task as a fixed sequence of instructions.
Some participants further imagined uses that extend beyond the immediate interaction. For example, one participant proposed using a wearable agent to locate misplaced belongings based on where objects had previously been observed. Such a use would extend situated reasoning across time, while requiring longer-term environmental memory beyond the capabilities examined in this study.

\subsubsection{Perceived Limitations}
Participants did not consider reasoning interaction necessary for every use of the system.
When they already knew how to proceed and needed only specific information, they preferred a direct answer.
\textit{P5} explained, \textit{``If I already know what I want to do and just need a few details, I would rather get the answer directly.''}
This preference suggests that the suitability of reasoning interaction depended on users' existing understanding and immediate purpose.

When participants wanted to engage, uncertainty about what the agent had perceived or referred to could impede interaction.
\textit{P15} was unsure whether an object or a change in its position had been registered: \textit{``I did not know whether I needed to keep my head still or whether it had already seen the change.''}
Other difficulties included being unable to identify a printer component referenced by the agent and repeatedly changing viewpoint when the agent missed an available work surface.
Participants could therefore know which issue they wanted to address but remain unsure what the agent had recognized or how to make the relevant physical information clear.
These difficulties left them uncertain whether to provide further input or proceed.

Response and presentation timing posed another limitation.
Participants described long waits followed by insufficient time to read the displayed reasoning.
\textit{P4} noted, \textit{``It took a while to respond, but then I could not keep up with the reasoning on screen.''}
Thus, receiving a response did not always give users enough time to understand it and participate before the reasoning continued.
Participants also expressed reservations about using the prototype for high-precision or safety-sensitive tasks, where perception or reasoning errors could have greater consequences.
These were concerns about potential use, rather than observed safety outcomes.

These findings distinguish between situations in which users did not need reasoning interaction and those in which they wanted to engage but were hindered by the system's perception, spatial references, or presentation.

\begin{figure*}[t]
    \centering
    \includegraphics[width=0.93\textwidth]{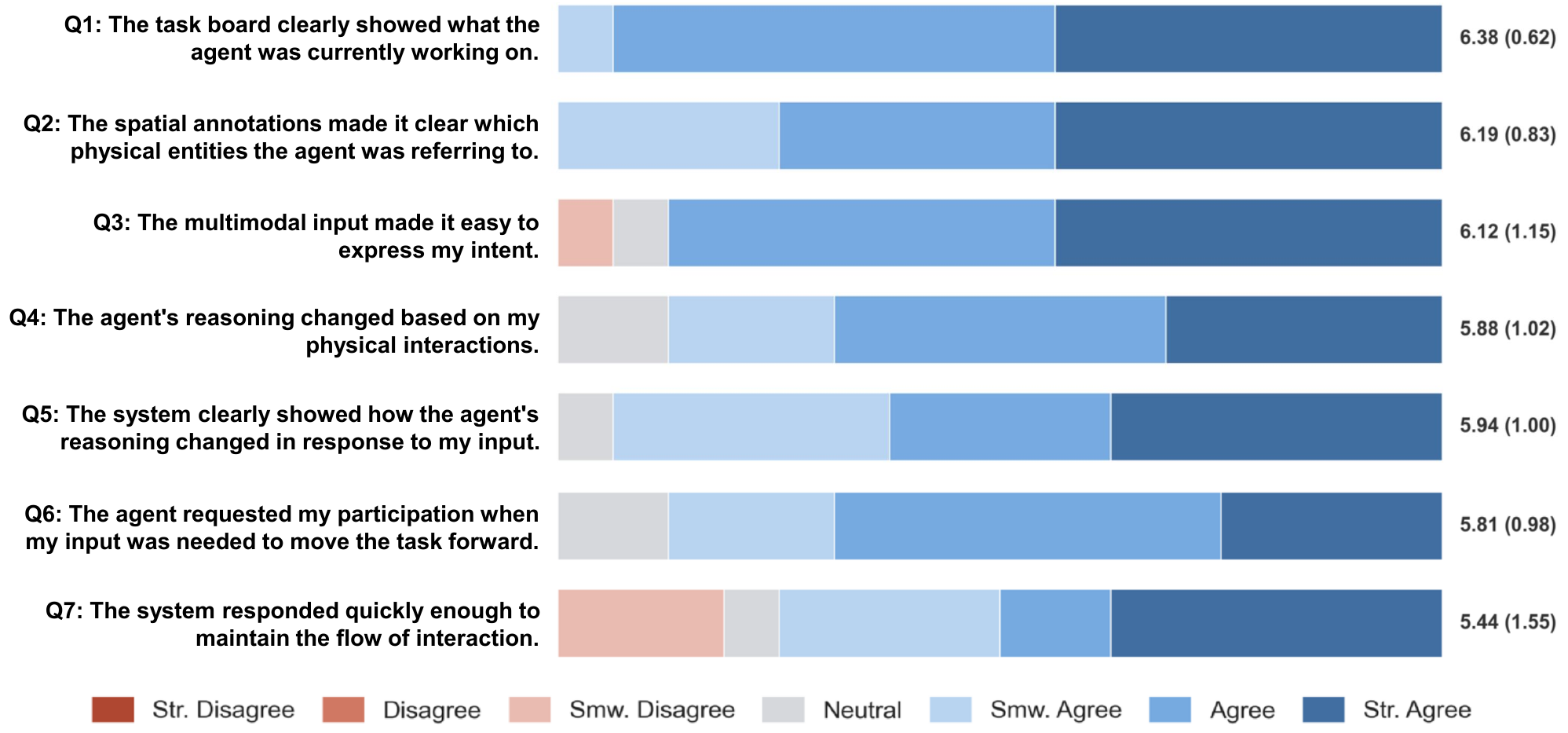}
    \caption{Overall usability ratings for InterReason after Session 2 ($N=16$). Bars show response distributions for seven items on a seven-point agreement scale. Values on the right are means with standard deviations in parentheses.}
    \label{fig:overall_system_evaluation}
    \Description{Horizontal stacked bars show seven-point agreement ratings from 16 participants after the exploratory session. Colors run from red for disagreement through gray for neutral to blue for agreement. All seven items have mean ratings above five. Means and standard deviations are: task board clarity, 6.38 and 0.62; spatial reference clarity, 6.19 and 0.83; expressing intent through multimodal input, 6.12 and 1.15; reasoning changes through physical interaction, 5.88 and 1.02; feedback showing reasoning updates, 5.94 and 1.00; relevant agent requests for participation, 5.81 and 0.98; and response speed, 5.44 and 1.55. Response speed receives the lowest average rating.}
\end{figure*}

\subsection{Overall System Usability}
\label{sec:overall_system_evaluation}

Figure~\ref{fig:overall_system_evaluation} summarizes participants' usability ratings after Session 2.
Participants rated the task board positively for communicating what the agent was currently working on (Q1: $M=6.38$, $SD=0.62$), and the spatial annotations for identifying the physical entities it referred to (Q2: $M=6.19$, $SD=0.83$).
They also rated multimodal input positively for expressing their intent (Q3: $M=6.12$, $SD=1.15$).
Ratings for reasoning changes through physical interaction, feedback on updates, and agent-solicited participation ranged from $M=5.81$ to $5.94$ (Q4--Q6).
Responsiveness received a comparatively lower rating (Q7: $M=5.44$, $SD=1.55$), indicating that response timing remained a usability concern.
The mean SUS score was $81.41$ ($SD=10.29$).

\subsection{Post-Study Performance Evaluation}
\label{sec:post_study_system_evaluation}

We conducted a post-study evaluation of system performance using logs recorded during the user study, focusing on response latency and operational reliability. The dataset contained 48 logs from 16 participants.

\textbf{Response Latency.}
We measured system response latency as the time between receiving the user's transcribed input and producing the first corresponding system response. This measure excludes speech transcription, client-side rendering, and the time users spent reading the response.
Table~\ref{tab:recorded_system_performance} summarizes latency across matched interactions in the two study tasks, separating visual entity resolution from model processing, following component-level reporting in prior work~\cite{lee2025imaginatear}. For the baseline, the first response was the agent output, whereas for InterReason, it was the first intermediate reasoning response. The measurements therefore reflect how quickly each interaction configuration responded to the user, rather than the time required to complete equivalent reasoning processes.
Mean response latency was 9.59 seconds for InterReason and 5.88 seconds for the baseline. Most of this difference came from model processing, which averaged 6.66 seconds for InterReason and 2.90 seconds for the baseline. The additional processing in InterReason reflects its interactive reasoning pipeline: instead of directly generating an answer and rationale, the system integrates new input into the current reasoning state and produces structured reasoning updates, which may require multiple model calls and output repair.

\begin{table}[t]
    \centering
    \small
    \caption{Backend response latency for study-task logs (mean $\pm$ SD, in seconds). Counts indicate matched input--response pairs. Visual resolution includes the recorded visual localization and entity-resolution stages. Model processing aggregates recorded model-call intervals without double-counting overlapping intervals; total latency additionally includes processing time not attributed to either stage.}
    \label{tab:recorded_system_performance}
    \Description{Backend response latency in seconds, reported as mean plus or minus standard deviation. For 78 baseline input-response pairs, visual resolution takes 2.97 plus or minus 2.19 seconds, model processing 2.90 plus or minus 1.33, and total latency 5.88 plus or minus 2.22. For 116 InterReason pairs, the corresponding values are 2.62 plus or minus 1.30, 6.66 plus or minus 3.56, and 9.59 plus or minus 3.76 seconds. Model processing accounts for most of the difference between conditions. The two conditions have different response endpoints: final output for the baseline and the first intermediate reasoning response for InterReason.}
    \begin{tabular}{@{}lrr@{}}
        \toprule
        Stage & Baseline ($n=78$) & InterReason ($n=116$) \\
        \midrule
        Visual resolution & $2.97 \pm 2.19$ & $2.62 \pm 1.30$ \\
        Model processing & $2.90 \pm 1.33$ & $6.66 \pm 3.56$ \\
        Total & $5.88 \pm 2.22$ & $9.59 \pm 3.76$ \\
        \bottomrule
    \end{tabular}
\end{table}

\textbf{Operational Reliability.}
We also evaluated backend stability by tracking whether each reasoning turn successfully produced and committed an update, required automatic repair, or failed to update the reasoning state.
Across the selected logs, InterReason recorded 256 reasoning turns. Of these, 225 committed successfully without repair, 21 committed after automatic repair, 8 ended with an error, and 2 were superseded or invalidated. Overall, 246 turns (96.1\%) successfully committed an update.
Automatic repair was triggered when a generated output failed validation. This occurred in 29 turns, and 21 of these cases (72.4\%) were successfully repaired and committed. These results indicate that validation and repair recovered most malformed outputs before they affected the reasoning state, although 8 validation failures remained unresolved.
The logs also contained seven initialization errors caused by API schema incompatibility and four baseline output-validation errors involving language or bounding-box constraints. These cases are reported separately and are not included in the 256 reasoning-turn denominator.
These measurements characterize backend execution reliability rather than the correctness of the reasoning or the quality of task outcomes.

\section{Discussion}
\label{sec:discussion}

\subsection{Reasoning as an Interaction Medium in Physical Tasks}
\label{sec:disc_participation}

\textbf{Understanding and Steering through Reasoning Participation.}
While the baseline provided rationales and supported iterative feedback, InterReason allowed users to interact with task reasoning while a decision was still being formed.
Participants reported that this access helped them better understand how the agent approached the task, identify opportunities to intervene, and see how their input informed subsequent assessments (Section~\ref{sec:results_rq1}).
They used the interface to identify and address misalignments, introduce or revise task requirements, and refer to earlier reasoning to make decisions (Section~\ref{sec:results_rq2}).
In Figure~\ref{fig:episode_timelines}a, P15 flagged a missed inspection while the diagnosis was still underway, prompting the agent to take another look at the paper path.
In Figure~\ref{fig:episode_timelines}b, P3 raised the coffee-station requirement while the agent was comparing work surfaces, and the agent incorporated it into the evaluation before recommending a layout.
Such early intervention allows users to shape task decisions before receiving a final recommendation, which may prevent rework.
Our findings also revealed that seeing how the agent approached the task sometimes prompted them to recognize requirements they had not previously considered or to initiate physical actions that informed subsequent reasoning, consistent with prior work showing how interaction with intermediate reasoning elements can help users develop their understanding of a problem~\cite{pang2026interactive}.
However, participants did not always see such participation as valuable.
Having to wait through familiar or already settled considerations or respond to further requests sometimes felt like unnecessary effort (Section~\ref{sec:results_rq1}).

\textbf{AR as a Medium for Interactive Reasoning.}
In InterReason, the AR interface presented reasoning alongside the relevant physical objects and regions, allowing participants to inspect it while interacting with the environment.
Our findings further reveal a two-way relationship between reasoning and physical activity. Agent reasoning sometimes prompted users to inspect particular conditions more closely, while users' observations and actions could reveal new information or alter the situation in ways that changed the reasoning. These interactions combine the use of action to uncover information~\cite{kirsh1994distinguishing} with situated presentation~\cite{lee2023design} and shared physical references~\cite{teng2026seeing}.
Together, these interactions illustrate how AR interfaces can connect developing reasoning with users' observation and action during physical tasks.

\textbf{Forms of Participation Across Physical Tasks.}
Our findings show that reasoning participation can take different forms across and within physical tasks. In layout design, participants often steered agent reasoning by introducing contextual knowledge or personal preferences, whereas in diagnosis they more often participated through observation and physical inspection. Even within diagnosis, some participants mainly carried out agent-requested checks, while others initiated further inspection after seeing what the agent was considering.
These patterns suggest that forms of participation depend on users' understanding of the task, their opportunities for physical inspection and action, and the issues under consideration.
The relatively structured diagnostic process also limited the opportunities one participant perceived for pursuing other questions.
Participation should thus be understood within the knowledge and task conditions of the interaction, rather than characterized solely by whether users corrected or redirected the agent.

\textbf{Reasoning Visibility and Selective Engagement.}
In our prototype, we adopted a persistent reasoning display to help participants follow the process.
Such visibility may be useful, as users sometimes identify misalignments or recognize previously unconsidered task issues only after seeing the agent's reasoning.
When users have a clear understanding of the task and the information needed, a focused or on-demand explanation (e.g., a concise rationale or an action preview) may suffice.
As P4 explained, \textit{``If I already know what needs to be done, a brief explanation of why it's doing something is enough.}
\textit{But when I'm unsure, I'd like to see more of its reasoning.''}
This calls for more context-aware agents that consider the task, the physical environment, and users' needs and capabilities when deciding on the scope and timing of presentation (e.g., using the agent's confidence in an interpretation to decide whether to display it or solicit user input) to help users follow task progress and give them clear opportunities to participate.

\textbf{Interaction Costs and Risks in Physical Tasks.}
Following developing task reasoning can require users to track updates, connect the agent's assessments to the physical objects or conditions they concern, and decide when to intervene.
Although participants reported lower Effort and Frustration with InterReason overall (Section~\ref{sec:results_rq1}), the pace of the interaction could make these demands harder to manage.
P4 described waiting for a response and then being unable to ``keep up with the reasoning on screen.''
When the agent proceeds before users can assess an update, they may lose the chance to influence a decision while it is still being formed.
In physical tasks, these interaction demands may also pose safety risks.
During movement or object manipulation, reading and interacting with reasoning elements could compete with attention to the physical environment, while panels and annotations could obscure relevant physical details.
These risks are especially relevant to high-precision or safety-sensitive tasks, such as machine assembly or electrical repair.
These risks warrant considering the time of interaction and placement of reasoning displays to promote user safety in physical activities~\cite{lee2025sensible}.

\subsection{Design Implications for Wearable Agents}

Our findings suggest several implications for designing future wearable agents that support users during physical tasks.

\textbf{Support Evolving Task Understanding.}
Wearable agents should not assume that users' goals, requirements, and concerns are fully specified in an initial request. Users may recognize additional constraints only after seeing how the agent approaches a problem or trying an action in the environment. Systems should allow users to clarify or revise requirements, preferences, and concerns throughout an activity, with subsequent assistance reflecting these changes.

\textbf{Keep Assistance Connected to the Physical Situation.}
Assistance should remain connected to the objects, regions, and physical conditions on which it depends. Users may rely on the environment to interpret suggestions, inspect uncertain conditions, and provide additional information through physical action. Wearable agents should make clear which physical objects and conditions their assistance concerns and allow users to clarify or update this information through speech, pointing, or physical interaction.

\textbf{Allow Participation to Shift as the Task Develops.}
Wearable agents should avoid constraining participation to a fixed interaction pattern. Users may respond to agent requests, initiate additional checks, or raise new concerns as the task develops, while agents may also request further input when needed. Agent requests should leave room for users to raise concerns beyond the requested information, while user-initiated questions should be able to develop into further inspection or checks with the agent.

\textbf{Adapt Interaction to Users' Current Needs and Attention.}
The detail presented to users and the participation expected of them should vary with their current needs and physical activity. Participants valued greater access when issues remained unresolved but often preferred the agent to proceed once they had enough information. Because detailed displays and repeated requests can also compete with attention to the physical activity, wearable agents should let users adjust the level of detail and their involvement, while managing presentation timing and placement to reduce interference with physical activity.

\subsection{Limitations and Future Work}
Our evaluation covered two controlled physical tasks and a short exploratory session in a laboratory setting. The task-specific guidance available to the agent may also have shaped the reasoning paths and forms of participation we observed, particularly in diagnosis. Evaluating a broader range of tasks, environments, and levels of domain experience would help clarify which interaction patterns generalize across physical tasks.
The prototype also faced limitations in perception, spatial reference, environmental updates, and response timing. Participants were sometimes uncertain about what the agent had recognized in the environment, and delays or presentation pacing could disrupt participation. These challenges are likely to become more important in dynamic settings, motivating more reliable sensing and clearer feedback about what the agent currently perceives.
Finally, our controlled comparison evaluated complete interaction configurations rather than isolating individual design mechanisms, and our measures focused primarily on users' interaction experience rather than objective reasoning or task quality. Longer-term studies could further examine how reasoning access and participation change with familiarity, how users respond to reasoning errors, and whether the understanding developed through interaction persists across tasks or sessions.

\section{Conclusion}
\label{sec:conclusion}

In this work, we explored developing task reasoning as an interaction medium for human--agent collaboration in physical tasks.
We introduced InterReason, an interactive reasoning framework and AR prototype that organize interaction around a shared representation of Task Considerations, Observations, and Interpretations, allowing users to inspect and participate in task reasoning through multimodal and physical interaction.
In a mixed-methods study with 16 participants, InterReason received higher ratings for awareness, steerability, and outcome satisfaction, and lower ratings for effort and frustration than an output-oriented baseline. Our findings revealed that participants identified new task concerns through interaction with reasoning, while their participation varied across task contexts and developed through both user initiative and agent requests. At the same time, continued involvement was not always desired.
These findings suggest that future wearable agents should accommodate evolving task understanding, keep assistance connected to the physical situation, and support flexible participation without requiring continuous user involvement.

\begin{acks}
We thank all reviewers for their invaluable feedback.
This work is partially supported by the NSF under the Future of Work at the Human-Technology Frontier (FW-HTF) 1839971 and NSF Partnerships for Innovation Technology Transfer (PFI-TT) 2329804.
We acknowledge the Feddersen Distinguished Professorship Funds.
We also thank Tata Consultancy Services for its gift in support of research on spatial user experiences.
Any opinions, findings, and conclusions expressed in this material are those of the authors and do not necessarily reflect the views of the funding agency.
\end{acks}

\bibliographystyle{ACM-Reference-Format}
\bibliography{Refs/reference}

\clearpage
\appendix
\section{Appendix}

\subsection{System Prompts}
\label{app:reasoning_prompt}

\begin{lstlisting}[
  abovecaptionskip=6pt,
  literate={--}{{\textendash}}1,
  caption={Condensed prompts for the Task Compiler, visual model, and Reasoning Core.},
  label={lst:system_prompt}
]
# Task Initialization

Convert the latest user request into a concise English Goal and objective. Preserve the user's meaning. Inspect the frozen interaction keyframe only to identify potentially relevant visible objects and detector terms; do not treat it as proof of task completion, infer hidden conditions, perform metric spatial reasoning, or advance execution.

Create up to six ordered Task Considerations with at most fifteen supporting checks in total. The last Task Consideration is final confirmation: acceptance or revision of one concrete proposal. Each other check must express a concrete task, physical, or user proposition that can be verified during subsequent reasoning.

Detector terms must name visually detectable object categories or components, not actions, properties, relations, regions, or abstract concepts. They specify what to search for, not what is present. Do not invent objects, measurements, availability, or user preferences.

Inputs: [USER REQUEST], [FROZEN KEYFRAME]
Output: [TASK-PLAN SCHEMA]

# Visual Localization

Inspect the current frame once. For each supplied target, return located, not visible, or ambiguous. For a located target, return a rough normalized search region and a brief description of the visible distinguishing cue. Use the target description to distinguish adjacent components or repeated objects; use only supplied target references.

Inspect each proposed detector term and return the actual visible object label, not visible, or ambiguous. A proposed term does not prove presence. Reject look-alike objects and do not infer hidden or off-screen objects.

Do not reason about the task. Search regions guide YOLOE localization and are not displayed as final bounding boxes. Return only the required schema.

Inputs: [FROZEN KEYFRAME], [TARGETS OR DETECTOR TERMS]
Output: [VISUAL LOCALIZATION SCHEMA]

# Situated Reasoning

Resolve the active supporting check within the current Task Consideration using the supplied evidence. Return one permitted tool call or a structured turn decision.

Read the latest user input before deciding. It may provide evidence, answer a pending request, correct an error, select a reasoning focus, or change the task. Never request information already supplied. Preserve completed work and established facts unless new evidence, user input, or subsequent reasoning warrants a revision. Revise only the affected elements and preserve unaffected reasoning. Apply each change once, at the smallest affected level. Skip remaining work only when the user explicitly requests it.

Use only evidence and physical references allowed by the reference contract. The first image is the frozen interaction keyframe; an optional contact sheet contains crops from that same frame, not new observations. Pointing is an attention cue, not proof of the user's intended reference. Object descriptions and search catalogs do not establish visual presence.

A claim that an object is currently visible requires current entity or crop evidence. If that evidence is absent, inspect the same frame once, then request a physical action that can reveal the target if necessary. Do not infer hidden objects or metric geometry from pixels. Metric spatial claims require verified spatial evidence or a spatial query.

Return one to three concise Observation--Interpretation pairs. State the observed condition and its implication for the task in natural English. Do not display internal identifiers, workflow instructions, or private chain-of-thought. Preserve evidence provenance in the structured output. Visual claims about physical objects must use their supplied entity references; user-only reports must not be assigned visual targets. Never invent a target or bounding box or ask the user to supply detector geometry.

Complete the active check when its evidence is sufficient. Otherwise use an available same-frame inspection or spatial query, or solicit one preference, judgment, embodied action, or final confirmation. After a tool result, use it with the unchanged frame evidence; do not repeat an established conclusion. If validation feedback is supplied, correct the reported contract error.

Inputs: [GOAL AND REASONING STATE], [LATEST USER INPUT], [FROZEN KEYFRAME], [VISIBLE ENTITIES], [REFERENCE CONTRACT], [OPTIONAL TOOL RESULT], [OPTIONAL VALIDATION FEEDBACK]
Output: [TOOL CALL OR TURN-DECISION SCHEMA]

# Structural Revision

Interpret an explicit user revision in the context of the existing task. Preserve the overall Goal unless the user replaces it. Return only the minimum operations permitted by the affected scope: established fact, supporting check, Task Consideration, or Goal. Preserve unaffected completed work and facts. Supersede contradicted facts and replace affected completed records rather than rewriting history in place. The backend assigns new identifiers.

Keep final confirmation as the last Task Consideration. If the user changes the task at that stage, insert or replace the affected task work before final confirmation; do not replace it with another confirmation. Revise relevant detector terms as needed. Do not infer new scene facts or advance execution during structural revision.

Inputs: [CURRENT PLAN], [USER REVISION], [AFFECTED SCOPE], [ESTABLISHED FACTS]
Output: [PLAN-REVISION SCHEMA]

# Final Confirmation

Interpret the user's reply in the context of the exact displayed proposal. Return accept, revise, or unclear. Acceptance with an added condition is a revision. Do not classify by keywords or require formal acceptance wording. Do not inspect the scene, reason further about the task, or call tools.

Inputs: [DISPLAYED PROPOSAL], [LATEST USER REPLY]
Output: [FINAL-CONFIRMATION SCHEMA]
\end{lstlisting}

\subsection{Study Materials}
\label{app:study_materials}

\begin{table}[H]
    \centering
    \caption{Post-task questions used in the controlled comparison. All items used a seven-point scale from 1 (Strongly Disagree) to 7 (Strongly Agree).}
    \label{tab:study_questionnaire}
    \Description{Six post-task questionnaire items use a seven-point scale from Strongly Disagree to Strongly Agree. Awareness asks whether the user understood the agent's current approach as the task developed. Steerability asks whether the user could direct the agent toward important issues or information. Influence asks whether user input meaningfully changed the agent's approach. Coordination asks whether the user and agent stayed coordinated. Value asks whether assistance was worth the attention and interaction required. Satisfaction asks whether the user was satisfied with the outcome.}
    \small
    \begin{tabularx}{\linewidth}{@{}lX@{}}
        \toprule
        Measure & Questionnaire item \\
        \midrule
        Awareness & As the task developed, I could understand the agent's current approach to the task. \\
        Steerability & I could direct the agent toward the issues or information I considered important. \\
        Influence & My input meaningfully changed how the agent approached the task. \\
        Coordination & The agent and I stayed coordinated as the task developed. \\
        Value & The benefits of this form of assistance were worth the attention and interaction it required. \\
        Satisfaction & I was satisfied with the outcome we reached. \\
        \bottomrule
    \end{tabularx}
\end{table}

\subsection{Counterbalancing Assignments}
\label{app:study_counterbalancing}

\begin{table}[H]
    \centering
    \caption{Counterbalanced task--condition assignments. Each assignment was used by four participants.}
    \label{tab:study_counterbalancing}
    \Description{Four counterbalanced task-condition assignments, each used by four participants. Assignment A: layout design with the baseline, then machine diagnosis with InterReason. B: machine diagnosis with InterReason, then layout design with the baseline. C: layout design with InterReason, then machine diagnosis with the baseline. D: machine diagnosis with the baseline, then layout design with InterReason. Each participant completes both tasks and experiences each condition once.}
    \small
    \begin{tabularx}{\linewidth}{@{}c*{2}{>{\raggedright\arraybackslash}X}@{}}
        \toprule
        Assignment & First task & Second task \\
        \midrule
        A & Layout Design:\newline Baseline & Machine Diagnosis:\newline InterReason \\
        B & Machine Diagnosis:\newline InterReason & Layout Design:\newline Baseline \\
        C & Layout Design:\newline InterReason & Machine Diagnosis:\newline Baseline \\
        D & Machine Diagnosis:\newline Baseline & Layout Design:\newline InterReason \\
        \bottomrule
    \end{tabularx}
\end{table}

\subsection{Controlled Comparison Statistics}
\label{app:rq1_statistics}

\begin{table}[H]
    \centering
    \small
    \caption{Descriptive statistics and paired Wilcoxon signed-rank tests for the controlled comparison ($N=16$). Condition values are mean $\pm$ SD. Questionnaire items use seven-point scales; raw NASA-TLX dimensions use 0--100 scales. Differences are computed as InterReason minus baseline.}
    \label{tab:rq1_statistics}
    \Description{Descriptive statistics and paired Wilcoxon signed-rank tests for 16 participants. Each entry below gives InterReason mean and standard deviation, baseline mean and standard deviation, mean difference, W, and p. Awareness: 5.38 and 1.45; 4.13 and 1.71; 1.25; 13.5; .043394. Steerability: 5.56 and 0.81; 3.94 and 1.69; 1.63; 12; .009949. Influence: 5.13 and 0.96; 4.63 and 1.31; 0.50; 20.5; .252594. Coordination: 4.75 and 1.44; 4.19 and 1.68; 0.56; 38.5; .374724. Value: 5.38 and 1.26; 4.88 and 1.15; 0.50; 20.5; .252594. Satisfaction: 5.56 and 1.15; 4.19 and 1.60; 1.38; 11; .027095. Mental Demand: 29.38 and 16.72; 38.75 and 18.30; minus 9.38; 44; .213527. Physical Demand: 28.75 and 16.48; 31.88 and 15.48; minus 3.13; 44.5; .607904. Temporal Demand: 23.75 and 20.78; 28.13 and 21.36; minus 4.38; 26.5; .561962. Performance: 71.25 and 17.27; 61.25 and 20.37; 10.00; 15.5; .064534. Effort: 32.50 and 19.49; 49.06 and 18.19; minus 16.56; 21; .014800. Frustration: 17.19 and 17.60; 30.94 and 15.30; minus 13.75; 22.5; .032829. The first six measures use seven-point scales; NASA-TLX dimensions use 0 to 100. Differences are InterReason minus baseline.}
    \setlength{\tabcolsep}{2pt}
    \begin{tabular*}{\linewidth}{@{\extracolsep{\fill}}lrrrrr@{}}
        \toprule
        Measure & InterReason & Baseline & \shortstack[r]{Mean\\difference} & $W$ & $p$ \\
        \midrule
        Awareness & $5.38 \pm 1.45$ & $4.13 \pm 1.71$ & $1.25$ & $13.5$ & $.043394$ \\
        Steerability & $5.56 \pm 0.81$ & $3.94 \pm 1.69$ & $1.63$ & $12$ & $.009949$ \\
        Influence & $5.13 \pm 0.96$ & $4.63 \pm 1.31$ & $0.50$ & $20.5$ & $.252594$ \\
        Coordination & $4.75 \pm 1.44$ & $4.19 \pm 1.68$ & $0.56$ & $38.5$ & $.374724$ \\
        Value & $5.38 \pm 1.26$ & $4.88 \pm 1.15$ & $0.50$ & $20.5$ & $.252594$ \\
        Satisfaction & $5.56 \pm 1.15$ & $4.19 \pm 1.60$ & $1.38$ & $11$ & $.027095$ \\
        \midrule
        Mental Demand & $29.38 \pm 16.72$ & $38.75 \pm 18.30$ & $-9.38$ & $44$ & $.213527$ \\
        Physical Demand & $28.75 \pm 16.48$ & $31.88 \pm 15.48$ & $-3.13$ & $44.5$ & $.607904$ \\
        Temporal Demand & $23.75 \pm 20.78$ & $28.13 \pm 21.36$ & $-4.38$ & $26.5$ & $.561962$ \\
        Performance & $71.25 \pm 17.27$ & $61.25 \pm 20.37$ & $10.00$ & $15.5$ & $.064534$ \\
        Effort & $32.50 \pm 19.49$ & $49.06 \pm 18.19$ & $-16.56$ & $21$ & $.014800$ \\
        Frustration & $17.19 \pm 17.60$ & $30.94 \pm 15.30$ & $-13.75$ & $22.5$ & $.032829$ \\
        \bottomrule
    \end{tabular*}
\end{table}

\end{document}